\documentclass[11pt,a4paper]{article}
\usepackage[T1]{fontenc}
\usepackage{lmodern,amsmath,amssymb,amsthm,mathtools,microtype,tikz}
\usepackage[margin=24mm]{geometry}
\usepackage{float,xcolor,enumitem,hyperref}
\usetikzlibrary{arrows.meta}
\definecolor{ink}{RGB}{26,65,84}
\definecolor{rust}{RGB}{156,65,35}
\hypersetup{colorlinks=true,linkcolor=ink,citecolor=ink,urlcolor=ink,pdftitle={A uniform spectral gap for a one-dimensional interacting insulator},pdfauthor={S. Del Vecchio, J. Fr\"ohlich, and A. Pizzo}}
\newtheorem{theorem}{Theorem}[section]
\newtheorem{lemma}[theorem]{Lemma}
\theoremstyle{definition}
\newtheorem{definition}[theorem]{Definition}
\newtheorem{remark}[theorem]{Remark}
\newtheorem*{remark*}{Remark}
\newcommand{\Om}{\Omega}
\newcommand{\one}{\mathbf 1}
\newcommand{\gap}{\operatorname{gap}}

\newcommand{\dist}{\operatorname{dist}}
\newcommand{\dG}{\mathrm d\Gamma}
\newcommand{\cF}{\mathcal F_{-}}
\newcommand{\wt}[2]{\lVert #1\rVert_{#2}}

\numberwithin{equation}{section}
\title{A uniform spectral gap for a one-dimensional interacting insulator}
\author{S. Del Vecchio\textsuperscript{1}, J. Fr\"ohlich\textsuperscript{2}, and A. Pizzo\textsuperscript{3}}
\newcommand{\affiliations}{%
  \textsuperscript{1}Dipartimento di Matematica, Universit\`a degli Studi di Bari Aldo Moro, Via E. Orabona 4, 70125 Bari, Italy\\
  \textsuperscript{2}Institut f\"ur Theoretische Physik, ETH-Z\"urich, Otto-Stern-Weg 1, 8093 Z\"urich, Switzerland\\
  \textsuperscript{3}Dipartimento di Matematica, Universit\`a di Roma ``Tor Vergata'', Via della Ricerca Scientifica 1, 00133 Roma, Italy}
\makeatletter
\renewcommand{\@maketitle}{%
  \begingroup
  \centering
  \vspace*{-1.15em}%
  {\LARGE \@title\par}%
  \vspace{0.55em}%
  {\large \@author\par}%
  \vspace{0.5em}%
  {\footnotesize\affiliations\par}%
  \vspace{0.5em}%
  {\normalsize\@date\par}%
  \endgroup
  \vspace{0.1em}}
\makeatother
\date{23 December 2026}
\begin{document}
\maketitle
\begin{abstract}
We study a one-dimensional lattice insulator with two fermion species, particles and holes, and locally bounded, charge-preserving interactions. The free one-particle Hamiltonian is $1-\tfrac12\Delta$, where $\Delta$ is the discrete Laplacian. At each endpoint of the chain we independently impose a Dirichlet or a combinatorial boundary condition. For sufficiently small real coupling $t$, we prove that the ground state is simple and neutral and that the spectral gap is at least one half in units of the particles' mass. The threshold of the coupling constant and the gap bound are uniform in the lattice spacing, the length of the chain and the choice of boundary conditions. The class of interactions includes a quartic polynomial in smeared fields that can create two particles and two holes from the vacuum. Our proof builds on the local Lie--Schwinger block-diagonalization method of~\cite{dfpr}. For $t\ne0$ we partition the lattice into disjoint cells of physical length of order $|t|^{-1/2}$ and implement rotations of the fermion modes associated with the sites around the cuts between the cells. Rotating pairs of modes across each cut converts the crossing bond into a positive energy on one cell. The remaining kinetic correction satisfies a uniform relative form bound, which permits an induction by local unitary conjugations. We also explain how the result extends to higher-dimensional lattices.
\end{abstract}

\vspace{-0.55em}
\section*{Introduction}
\pdfbookmark[1]{Introduction}{intro}
\begingroup\fontsize{10pt}{11.8pt}\selectfont
In the particle--hole description of a band insulator, the vacuum represents a filled valence band and an empty conduction band. Promoting an electron across the band gap creates a particle in the conduction band and leaves a hole in the valence band. In the model studied in this paper, the free Hamiltonian assigns an energy of at least one unit to each electron in the conduction band and to each hole in the valence band. A neutral excitation requires at least one such pair and thus costs at least two units of energy.

A more realistic description must account for how interactions between particles and holes modify this picture and the energy required to excite the system. To this end, we study a class of Hamiltonians that includes quartic interactions between particles and holes. These interactions preserve charge, yet they can create two particles and two holes out of the vacuum. Even the ground state can therefore contain particle--hole pairs. To measure the cost of an excitation we must compare its energy with that of the \emph{interacting} ground state.

We study the gap $E_1(H)-E_0(H)$ between the two lowest eigenvalues of the many-body Hamiltonian $H$ on the full Fock space, counted with multiplicity. A lower bound on this gap applies to both neutral and charged excitations. Does the gap remain bounded away from zero as the chain grows at fixed weak coupling?

At fixed lattice spacing $\varepsilon$, stability of the gap under weak local perturbations is known for gapped free lattice fermions, uniformly in the system size~\cite{hastings,koma,drs}. For our model we prove that both the admissible range of couplings and the positive lower bound on the gap can be chosen independently of $\varepsilon$, with the same bounds for all four choices of boundary conditions.

% Introductory paragraphs.
\makeatletter
\renewcommand{\paragraph}{\@startsection{paragraph}{4}{\z@}%
  {1.4ex \@plus .4ex \@minus .2ex}{-1em}{\normalfont\bfseries}}
\makeatother
\paragraph{Stability under local perturbations.}
Kennedy and Tasaki in~\cite{kt} combined a nonlocal unitary transformation with a convergent cluster expansion to establish the Haldane phase in a class of antiferromagnetic spin-$1$ chains. For a class of classical lattice Hamiltonians with a product ground state, Yarotsky~\cite{yar} used a convergent cluster expansion to prove stability of the spectral gap under relatively form-bounded perturbations.

When the ground-state energy is degenerate, a perturbation may split it into a band. For commuting projector Hamiltonians with periodic boundary conditions satisfying topological order conditions, Bravyi, Hastings and Michalakis~\cite{bhm} proved, by means of an iterative block-diagonalization based on unitary conjugations, that this band remains separated from the rest of the spectrum by a uniform spectral gap. In a subsequent paper, Bravyi and Hastings~\cite{bh} simplified the proof by employing \mbox{quasi-adiabatic continuation}, a technique introduced by Hastings~\cite{hlsm} and further developed by Hastings and Wen~\cite{hw}. This technique was subsequently formulated in terms of spectral flow by Bachmann, Michalakis, Nachtergaele and \mbox{Sims}~\cite{bmns}. Michalakis and Zwolak~\cite{mz} employed the spectral flow to extend the stability result to frustration-free Hamiltonians with periodic boundary conditions, under hypotheses of local topological quantum order and a~local~gap.

Boundary conditions matter because excitations near the endpoints of a chain can lie below the bulk excitation threshold. Using the spectral flow, Moon and Nachtergaele~\cite{mn} distinguished the effects of bulk and boundary perturbations on gaps of frustration-free spin and fermion chains with open boundary conditions. By adapting this method to the GNS representation of the infinite-volume ground state, Nachtergaele, Sims and Young~\cite{nsy} proved stability of the bulk gap for a class of frustration-free spin systems without assuming a uniform gap in finite volumes.

Abdul-Rahman, Lemm, Lucia, Nachtergaele and Young~\cite{allny} proved a uniform spectral gap for the AKLT model on the hexagonal lattice with $n\ge3$ spin-$1$ sites inserted along each edge. Lucia, Moon and Young~\cite{lmy} applied the criterion of~\cite{nsy} to prove stability of the bulk gap for the decorated AKLT model when $n\ge5$.

For the XXZ chain in a magnetic field~\cite{xxz} and the open AKLT chain~\cite{aklt}, Del Vecchio, Fr\"ohlich, Pizzo and Ranallo showed how perturbations near the endpoints can split the lowest energy levels. While completing this work, we became aware of a preprint by Teufel~\cite{teufel} concerning the local determination of low-energy states and the stability of the bulk gap in quantum spin chains.

\paragraph{Weakly interacting fermions.}
Hastings~\cite{hastings} studied the stability of gapped free fermions by adjoining a second copy of the system. Koma~\cite{koma} developed this approach for lattice fermions without assuming translation invariance. In~\cite{drs}, De Roeck and Salmhofer proved persistence of the gap at fixed mesh by a convergent expansion for fermionic correlations. They used bounds on the free covariance and the interaction kernels to control the decay of truncated correlations in imaginary time.

\paragraph{Comparison with other fermion models.}
Two recent results illustrate the distinction between neutral and charged excitations. For the Haldane pseudopotential at filling $1/3$ on a sufficiently thin torus, Lemm, Nachtergaele, Schraven, Warzel and Young~\cite{lnswy} proved a uniform lower bound on the neutral gap above the three Laughlin ground states at fixed particle number. For the half-filled Hubbard model on arbitrary graphs, Grover~\cite{grover} derived an explicit lower bound on the cost of adding or removing electrons at sufficiently strong on-site repulsion. Such a charge gap is compatible with gapless neutral excitations.

\paragraph{Mass gap in relativistic quantum field theory.}
In the context of relativistic quantum field theory in the continuum, Glimm, Jaffe and Spencer~\cite{gjs} established the existence of a mass gap for the weakly coupled $P(\phi)_2$ model by means of a convergent cluster expansion. Their decomposition of the free covariance, based on the introduction of Dirichlet boundaries and the use of Brownian motion, bears some resemblance to the twisting of the lattice Laplacian obtained by the procedure introduced in Section~\ref{geom}.

\paragraph{The twisted lattice Laplacian.}
In~\cite{fp} two of the present authors introduced an iterative Lie--Schwinger block-diagonalization for weakly coupled quantum chains. In~\cite{dfpr} this method was extended to interactions that are form-bounded with respect to the on-site Hamiltonians. For higher-dimensional lattices with bounded interactions, see~\cite{dfprhigh}.

Following~\cite{dfprhigh,fp}, we organize the interaction terms according to their spatial supports. In the present paper we first introduce a coarse graining of these terms by partitioning the chain into disjoint cells. As in~\cite{aklt}, the size of the cells depends on the coupling constant $t$. The free vacuum factorizes over the disjoint cells. The obstacle to applying this method directly is to control the kinetic energy of the bond across each cut uniformly in the lattice spacing. To this end we implement a rotation on the fermions' one-particle spaces so as to incorporate the kinetic energy of that bond into the reference kinetic operator of one cell, as explained in Section~\ref{geom}. By Lemma~\ref{fold}, the resulting correction has relative form bound $O(\ell^{-1})$ with respect to the kinetic energy of the two neighboring cells of physical length $\ell$. For the smeared quartic interaction, the contribution collected over one cell has norm $O(|t|\ell)$. Setting $\ell:=|t|^{-1/2}$ makes both bounds of order $\sqrt{|t|}$ independently of the number of modes per cell. We then adapt the induction of~\cite{dfpr} to control the local gap at every step. Here we use Lie--Schwinger unitary conjugations whose construction avoids series expansions and relies directly on the eigenvalue equation.

For ease of exposition we give the full proof in one dimension. In Appendix~\ref{app:higher} we identify the properties of the rotated Hamiltonian needed for the higher-dimensional induction of~\cite{dfphigh}.

For sufficiently small $|t|$, Theorem~\ref{indthm} gives a gap of at least $1/2$ on the full Fock space for the general lattice interactions of Subsection~\ref{sub:results}. For the quartic interaction, smearing gives the required local norm bound. The threshold of the coupling constant depends on the smearing function and the \mbox{two-body potential}.

\par\endgroup
\section{The lattice model and the uniform gap theorem}
In this section we present the setup (Subsections~\ref{sub:coords}--\ref{sub:interacting}) and we state our main result in Subsection~\ref{sub:results}.

\begingroup
\setlength{\abovedisplayskip}{6pt plus 2pt minus 2pt}
\setlength{\belowdisplayskip}{6pt plus 2pt minus 2pt}
\setlength{\abovedisplayshortskip}{2pt plus 1pt}
\setlength{\belowdisplayshortskip}{4pt plus 1pt minus 1pt}
\subsection{Coordinates, boundary conditions and the one-particle Hamiltonian}\label{sub:coords}
\begin{definition}[Physical coordinates and microscopic site indices]\label{def:coordinates}
Let $L>1$. The one-dimensional space is the interval $\Lambda:=[1,L]$ and its length is $d:=L-1$. Capital letters $X,Y\in\Lambda$ denote macroscopic positions in physical space.
\begin{samepage}
\par We choose $0<\varepsilon\le1$ with $d/\varepsilon\in\mathbb N$ and define
\begin{equation}\label{coordinates}
 n:=1+d/\varepsilon,\qquad \Lambda_\varepsilon:=\{1,\ldots,n\},\qquad
 X_i:=1+\varepsilon(i-1)\quad(i\in\Lambda_\varepsilon).
\end{equation}
We call every mesh satisfying these conditions admissible.\par
\end{samepage}
\noindent The integer $i$ is a microscopic site index and $X_i$ is its macroscopic coordinate in physical space. For an integer offset $\kappa$ with $i+\kappa\in\Lambda_\varepsilon$, the displacement is $X_{i+\kappa}-X_i=\varepsilon\kappa$. For $\mathcal I\subseteq\Lambda$ we write
\begin{equation}\label{sites}
 \mathcal I_\varepsilon:=\{i\in\Lambda_\varepsilon:X_i\in \mathcal I\}.
\end{equation}
\end{definition}

\begin{definition}[Endpoint conditions and one-particle Hamiltonian]\label{def:dirichlet}
We choose $\boldsymbol{\sigma}:=(\sigma_-,\sigma_+)\in\{0,1\}^2$, with $-$ referring to the left endpoint and $+$ to the right endpoint. At each end $1$ denotes a Dirichlet condition and $0$ a combinatorial condition. Both fermion species have the same boundary conditions. We usually suppress $\boldsymbol{\sigma}$ in the notation.

We equip $\mathbb C^n$ with its standard Euclidean scalar product. For $u\in\mathbb C^n$ we introduce auxiliary values one mesh spacing beyond the chain,
\begin{equation}\label{exterior}
 u_0:=(1-\sigma_-)u_1,\qquad
 u_{n+1}:=(1-\sigma_+)u_n .
\end{equation}
At an endpoint with a Dirichlet condition the exterior value is zero. At an endpoint with a combinatorial condition the exterior value equals the endpoint value, so only the bond to the neighboring site inside the chain contributes to the Laplacian there. In units in which the mass of particles and holes is one, we define
\begin{equation}\label{hlattice}
 (\Delta^{\boldsymbol{\sigma}}_{\Lambda,\varepsilon}u)_i
 :=\frac{u_{i+1}-2u_i+u_{i-1}}{\varepsilon^2},\qquad
 h_\varepsilon:=1-\tfrac12\Delta^{\boldsymbol{\sigma}}_{\Lambda,\varepsilon}.
\end{equation}
\end{definition}
Summation by parts gives
\begin{equation}\label{latt}
 \langle u,h_\varepsilon u\rangle
 =\sum_{i=1}^{n}|u_i|^2+
 \frac1{2\varepsilon^2}\left(
   \sum_{i=1}^{n-1}|u_{i+1}-u_i|^2
   +\sigma_-|u_1|^2+\sigma_+|u_n|^2\right).
\end{equation}
All the kinetic terms are nonnegative, so $h_\varepsilon\ge1$ for every $L$, $\varepsilon$ and $\boldsymbol{\sigma}$. For $\boldsymbol{\sigma}=(0,0)$ the constant mode has one-particle energy exactly one.

\subsection{The two fermion species, the vacuum and the charge}
\begin{definition}[Fock space and canonical fields]\label{def:fock}
The one-particle space $\mathcal K$ and the fermionic Fock space $\mathcal H_{\Lambda,\varepsilon}$ are
\begin{equation}\label{fockspace}
 \mathcal K:=\mathbb C^n\oplus\mathbb C^n,\qquad
 \mathcal H_{\Lambda,\varepsilon}:=\cF(\mathcal K)
 :=\bigoplus_{r=0}^{2n}\bigwedge^r\mathcal K .
\end{equation}
The zero-particle sector is the subspace generated by the normalized vacuum $\Omega$. The two summands of the one-particle space correspond to particles $\phi$ and holes $\psi$. For $F\in\mathcal K$ we write $c^*(F)$ for the fermionic creation operator and $c(F):=c^*(F)^*$ for the annihilation operator. With the scalar product linear in its second entry, $c^*$ is linear and $c$ antilinear. Their canonical anticommutation relations (CAR) are
\begin{equation}\label{car}
 \{c(F),c^*(G)\}=\langle F,G\rangle\one,\qquad
 \{c(F),c(G)\}=\{c^*(F),c^*(G)\}=0,
\end{equation}
where, for operators $O_1,O_2$, $\{O_1,O_2\}:=O_1O_2+O_2O_1$. For a wave function $f$ of a single fermion species, we define the particle fields in the first summand and the hole fields in the second by
\begin{equation}\label{speciesfields}
\begin{aligned}
 a(f)&:=c(f\oplus0), & a^*(f)&:=c^*(f\oplus0),\\
 b(f)&:=c(0\oplus f),     & b^*(f)&:=c^*(0\oplus f).
\end{aligned}
\end{equation}
Every particle field anticommutes with every hole field because the two summands are orthogonal. The CAR give $\|c^*(F)\|=\|c(F)\|=\|F\|$. We denote by $e_i$ the unit vector at site $i$ and set $a_i:=a(e_i)$ and $b_i:=b(e_i)$.
\end{definition}

For a one-particle operator $k$, its second quantization $\dG(k)$ sums $k$ over the $r$ coordinates in the sector $\bigwedge^r\mathcal K$ and vanishes on the vacuum. The number operators for particles and holes, the total number operator and the charge operator are
\begin{equation}\label{charge}
 N_\phi:=\dG(1\oplus0),\quad N_\psi:=\dG(0\oplus1),\quad
 N:=N_\phi+N_\psi,\qquad \mathcal Q:=N_\psi-N_\phi .
\end{equation}
The neutral subspace is $\ker\mathcal Q$. In terms of the fields $a$ and $b$, $\mathcal Q=\sum_{i=1}^n(b_i^*b_i-a_i^*a_i)$. The free Hamiltonian is
\begin{equation}\label{freeL}
 H_{0,\Lambda,\varepsilon}:=\dG(h_\varepsilon\oplus h_\varepsilon).
\end{equation}
By \eqref{latt}, $H_{0,\Lambda,\varepsilon}\ge N$. The vacuum is its unique ground state up to a phase, and the spectral gap above it is at least one. For each set $\mathcal X\subseteq\Lambda_\varepsilon$ of sites we define
\begin{equation}\label{vac:local}
 N(\mathcal X):=\sum_{i\in \mathcal X}(a_i^*a_i+b_i^*b_i),\qquad
 P^{(-)}(\mathcal X):=\one_{\{0\}}(N(\mathcal X)),\qquad P^{(+)}(\mathcal X):=1-P^{(-)}(\mathcal X).
\end{equation}
On the Fock space associated with $\mathcal X$, $P^{(-)}(\mathcal X)$ projects onto the subspace generated by its vacuum. On the full Fock space this projection acts as the identity on the tensor factors associated with the sites in $\Lambda_\varepsilon\setminus \mathcal X$. We recall that even operators on disjoint site sets commute.

\subsection{Smeared lattice fields and the quartic interaction}
We consider locally bounded interactions that commute with the charge $\mathcal Q$. Of particular interest are interactions for which $W\Omega$ has a nonzero component orthogonal to $\Omega$, since the free vacuum then ceases to be an eigenvector of $H_{0,\Lambda,\varepsilon}+tW$ for $t\ne0$. The quartic interaction below allows this through the creation of two particles and two holes. Subsection~\ref{sub:results} describes the general class of interactions.

\begin{definition}[Smearing and interaction kernel]\label{def:fields}
We fix $\eta\in C_c^\infty(\mathbb R)$ and a real even $V\in C_c(\mathbb R)$, both supported in $[-1,1]$ and independent of $\varepsilon$ and $L$. For $i,s\in\Lambda_\varepsilon$ we define
\begin{equation}\label{smeared}
 (f^\varepsilon_i)_s:=\sqrt{\varepsilon}\,\overline{\eta(X_i-X_s)},\qquad
 A_i^\varepsilon:=a(f_i^\varepsilon),\qquad
 B_i^\varepsilon:=b(f_i^\varepsilon).
\end{equation}
For example, $A_i^\varepsilon=\sqrt\varepsilon\sum_{s=1}^n\eta(\varepsilon(i-s))a_s$, and likewise for $B_i^\varepsilon$. The factor $\sqrt{\varepsilon}$ gives a norm bound uniform in the mesh. Indeed, at most $1+2/\varepsilon$ sites contribute, so
\begin{equation}\label{fieldbound}
 \|A_i^\varepsilon\|^2=\|B_i^\varepsilon\|^2=\|f_i^\varepsilon\|^2
 =\varepsilon\sum_{s=1}^n|\eta(X_i-X_s)|^2
 \le (2+\varepsilon)\|\eta\|_\infty^2 .
\end{equation}
\end{definition}

\begin{definition}[Quartic interaction]\label{def:quartic}
For $i,j\in\Lambda_\varepsilon$ we abbreviate $A_k^\varepsilon,B_k^\varepsilon$ to $A_k,B_k$ for $k=i,j$ in the following monomials. We suppress the arguments $(i,j)$ on the left.
\begin{align*}
 \mathfrak{D}_\phi&:=A_i^*A_j^*A_j A_i,&\mathfrak{D}_\psi&:=B_i^*B_j^*B_j B_i,\\
 \mathfrak{D}_{\psi\phi}&:=B_i^*A_j^*A_j B_i,&
 \mathfrak{E}&:=B_j^*A_i^*A_jB_i,\\
 \mathfrak{T}_\phi&:=A_i^*B_j^*A_j^*A_i,&
 \mathfrak{T}_\psi&:=B_i^*A_j^*B_j^*B_i,\\
 \mathfrak{F}_4&:=A_i^*B_j^*A_j^*B_i^*,&
 \mathfrak{J}&:=A_i^*B_i^*B_j A_j .
\end{align*}
The exchange term $\mathfrak E$ exchanges the modes $f_i^\varepsilon$ and $f_j^\varepsilon$ occupied by a hole and a particle, respectively. The term $\mathfrak J$ transfers a particle--hole pair from $f_j^\varepsilon$ to $f_i^\varepsilon$. We introduce the self-adjoint combination
\begin{equation}\label{poly}
\begin{aligned}
 \mathcal P_\varepsilon(i,j):={}&\mathfrak D_\phi+\mathfrak D_\psi+\mathfrak D_{\psi\phi}
 +\tfrac12(\mathfrak E+\mathfrak E^*)+\tfrac12(\mathfrak J+\mathfrak J^*)\\
 &+\mathfrak T_\phi+\mathfrak T_\phi^*+\mathfrak T_\psi+\mathfrak T_\psi^*
 +\mathfrak F_4+\mathfrak F_4^* .
\end{aligned}
\end{equation}
\end{definition}
Every monomial in \eqref{poly} has even parity and preserves $\mathcal Q$. Only $\mathfrak F_4(i,j)$ can act nontrivially on $\Omega$. It creates two particles and two holes.

\subsection{The interacting Hamiltonian on the lattice}\label{sub:interacting}
\begin{definition}[Interaction and Hamiltonian]\label{def:lattice}
For a real coupling constant $t$ we define the interaction $W_{\Lambda,\varepsilon}$ and the Hamiltonian $H^\Lambda_\varepsilon(t)$ by
\begin{equation}\label{latW}
 W_{\Lambda,\varepsilon}:=\varepsilon^2\sum_{i,j=1}^n
 V\big(\varepsilon(j-i)\big)\mathcal P_\varepsilon(i,j),
\end{equation}
\begin{equation}\label{ham}
 \boxed{H^{\Lambda}_{\varepsilon}(t):= H_{0,\Lambda,\varepsilon}+tW_{\Lambda,\varepsilon}.}
\end{equation}
\end{definition}
We have $\mathfrak E(i,j)^*=\mathfrak E(j,i)$ and $\mathfrak J(i,j)^*=\mathfrak J(j,i)$. Since $V$ is even, interchanging $i$ and $j$ in~\eqref{latW} shows that averaging either monomial with its adjoint leaves the full sum unchanged. The symmetric combinations in \eqref{poly} ensure that the contribution at each fixed $i$ is itself self-adjoint.

In~\eqref{latW}, for fixed $i$ the support of $V$ restricts the sum to $j$ with $|X_j-X_i|\le1$. By the support of $\eta$, each field acts within one physical unit of $X_i$ or $X_j$. Hence the sum over $j$ is supported on sites $s$ with
\[
 X_s\in[X_i-2,X_i+2]\cap[1,L].
\]
The support restrictions on $\eta$ and $V$ give, uniformly for $0<\varepsilon\le1$,
\begin{equation}\label{samplebound}
 q_\varepsilon:=\varepsilon\sum_{\kappa\in\mathbb Z}|\eta(\varepsilon\kappa)|^2
 \le3\|\eta\|_\infty^2,\qquad
 v_\varepsilon:=\varepsilon\sum_{\kappa\in\mathbb Z}|V(\varepsilon\kappa)|
 \le3\|V\|_\infty,
\end{equation}
in particular $\|A_i^\varepsilon\|^2,\|B_i^\varepsilon\|^2\le q_\varepsilon$.

\subsection{The uniform gap for general local interactions}\label{sub:results}
Our proof builds on the local Lie--Schwinger block-diagonalization method of~\cite{dfpr}. As explained in Section~\ref{geom}, we introduce a coarse graining (see also~\cite{aklt,xxz}) by partitioning the lattice into disjoint cells $\mathcal C_J$. Hence we consider a macroscopic lattice whose spacing in physical space is of order $|t|^{-1/2}$, where $t\ne0$ is the coupling constant. If the length of $\Lambda$ is less than the reference length $\ell:=|t|^{-1/2}$, we take a single cell. We denote the number of cells by $N^{\mathrm{cell}}$.

\paragraph{Physical lengths and cell counts.}
Throughout the paper, one \emph{physical unit} is a displacement of one in the coordinate $X$. Neighboring microscopic sites are a physical distance $\varepsilon$ apart. We call the macroscopic lattice the \emph{chain of cells} and index its sites by $J$. For \emph{aligned} cells (see Remark~\ref{rem:aligned} in Subsection~\ref{sub:disjoint}), increasing $J$ by one shifts the left endpoint by $\ell$ physical units. An interval of $K$ consecutive aligned cells has physical length $K\ell$ and contains $K-1$ internal edges. (See also Figure~\ref{fig:scales}.) The induction orders intervals by their number of cells $K$.

\paragraph{The general lattice Hamiltonian.}
For the quartic interaction in \eqref{ham}, we group the summands in \eqref{latW} according to the cell containing the first macroscopic position $X_i$. We denote by $W_{J,\varepsilon}$ the contribution to $W_{\Lambda,\varepsilon}$ from $\mathcal C_J$ and set $V^{\mathrm{bare}}_{J,\varepsilon}:=\ell^{-1}W_{J,\varepsilon}$. The identity $t\ell=\operatorname{sgn}(t)\sqrt{|t|}$ leads us to define
\begin{equation}\label{generalH}
 \boxed{\displaystyle
 H^\Lambda_{\varepsilon,\mathrm{bare}}(t):=H_{0,\Lambda,\varepsilon}
  +\operatorname{sgn}(t)\sqrt{|t|}
    \sum_{J=1}^{N^{\mathrm{cell}}}V^{\mathrm{bare}}_{J,\varepsilon}.}
\end{equation}
With this choice of $V^{\mathrm{bare}}_{J,\varepsilon}$ we recover \eqref{ham}, since the disjoint cells give $\sum_J W_{J,\varepsilon}=W_{\Lambda,\varepsilon}$. At $t=0$ we set $H^\Lambda_{\varepsilon,\mathrm{bare}}(0):=H_{0,\Lambda,\varepsilon}$.

More generally, we allow $V^{\mathrm{bare}}_{J,\varepsilon}$ to be any self-adjoint element of the even CAR algebra generated by the fields at sites $i$ with $\dist(X_i,\mathcal C_J)\le 2$. We measure this distance in physical units, so $\dist(X_i,\mathcal C_J):=\inf_{X\in\mathcal C_J}|X_i-X|$. We assume
\begin{equation}\label{generalassumptions}
 [V^{\mathrm{bare}}_{J,\varepsilon},\mathcal Q]=0,\qquad
 \sup_{t,L,\varepsilon,J}\|V^{\mathrm{bare}}_{J,\varepsilon}\|\le\mathcal{V}<\infty .
\end{equation}
The supremum is taken over the family of potentials and small nonzero values of the coupling constant under consideration. The potentials may depend on $t$ and $L$. We allow either sign of $t$ and norm-convergent series of even field monomials satisfying these hypotheses. For the quartic interaction, Lemma~\ref{bare} applied to~\eqref{bareblocks} bounds the contribution of each $i$ to $V^{\mathrm{bare}}_{J,\varepsilon}$ by $\mathcal O_{\eta,V}(\varepsilon/\ell)$. A cell contains at most $2\ell/\varepsilon+1$ sites (Remark~\ref{rounded}), so $\|V^{\mathrm{bare}}_{J,\varepsilon}\|=\mathcal O_{\eta,V}(1)$.

For a self-adjoint Hamiltonian $H$ we denote its two lowest eigenvalues, counted with multiplicity, by $E_0(H)$ and $E_1(H)$ and define $\gap H:=E_1(H)-E_0(H)$.

\paragraph{Uniform gap for general local potentials (Theorem~\ref{indthm}).}
There exists $t_{\mathcal{V}}>0$, depending only on $\mathcal{V}$ (see~\eqref{generalassumptions}), such that, for $|t|\le t_{\mathcal{V}}$, the Hamiltonian \eqref{generalH} has a simple neutral ground state and a gap of at least $1/2$, uniformly in $L$, the admissible mesh spacing $\varepsilon$ and the choice $\boldsymbol{\sigma}$ of boundary conditions. At $t=0$ this follows from~\eqref{freeL} and $h_\varepsilon\ge1$.

\paragraph{Rationale of the proof.}
At each cut between adjacent cells, we rotate pairs of modes on opposite sides of the cut. This converts the crossing bond, whose kinetic energy carries the coefficient $1/(2\varepsilon^2)$, into a positive contribution to the reference kinetic operator of one cell. Spreading the rotation over a fixed fraction of a cell gives a kinetic correction of order $\ell^{-1}$ in relative form norm. The interaction associated with one cell in \eqref{generalH} has norm $\mathcal O(\sqrt{|t|})$. For $\ell=|t|^{-1/2}$ both estimates are of order $\sqrt{|t|}$, uniformly in $\varepsilon$ and $L$.

After rotating, we choose for each perturbation term an interval of consecutive cells containing its support. For example, the kinetic correction at the cut between cells $J$ and $J+1$ acts only on these two cells. We add all terms assigned to the same interval to obtain its initial effective potential. Then we iteratively apply local unitary Lie--Schwinger conjugations to intervals of increasing length, measured in cells.

\paragraph{Contents of the paper.}
In Section~\ref{geom} we define the cells and cuts and estimate the twisted kinetic energy. In Section~\ref{initialsec} we establish the support and relative form bounds for the initial potentials of the general lattice Hamiltonian. In Section~\ref{single} we construct one local Lie--Schwinger conjugation. In Section~\ref{ind} we prove the lattice gap theorem by induction. Appendix~\ref{app:fold} contains the proof of Lemma~\ref{fold}. Appendix~\ref{app:higher} explains how to extend the argument to higher dimensions.

\section{Coarse graining and the twisting of the Laplace operator}\label{geom}
In Subsection~\ref{sub:disjoint} we partition the lattice into disjoint cells $\mathcal C_J$. In Subsection~\ref{sub:bin} we decompose the quartic interaction into terms $F_u$ supported on one or two adjacent cells. In Subsection~\ref{foldsec} we define the rotation $\mathcal R$ across each cut between cells. In Subsection~\ref{sub:kinetic} we assign the crossing bond energy to one cell and bound the remaining two-cell correction. In Subsection~\ref{sub:width} we choose the rotation width to keep this correction small uniformly in the mesh.

\subsection{Disjoint lattice cells and intervals of the chain}\label{sub:disjoint}
Without loss of generality, from now on we take $t>0$ in our proofs. For the coarse graining we choose the reference physical length of a cell to be
\begin{equation}\label{scales}
 \ell:=\frac{1}{\sqrt{t}}.
\end{equation}
By Definition~\ref{def:coordinates}, $d/\varepsilon\in\mathbb N$. In Sections~\ref{geom}--\ref{ind} we first assume
\[
 \ell\ge32,\qquad \ell\in\mathbb N,\qquad
 d/\ell\in\mathbb N,\qquad \ell/\varepsilon\in\mathbb N.
\]
\begin{remark}[Aligned cells]\label{rem:aligned}
We call the cells \emph{aligned} when they have length $\ell$ and all their endpoints lie on the mesh. The condition $\ell/\varepsilon\in\mathbb N$ ensures this alignment. Since $\ell\in\mathbb N$, each cell is a union of the unit intervals of Subsection~\ref{sub:bin}. The endpoints of the unit intervals need not all lie on the mesh, so $\varepsilon^{-1}\in\mathbb N$ is unnecessary. Remark~\ref{rounded} covers all admissible meshes and lengths, including boxes shorter than $\ell$.
\end{remark}

\begin{definition}[Physical cells, their microscopic sites and intervals of the chain]\label{def:interval}
We denote the number of cells by $N^{\mathrm{cell}}:=d/\ell$ and set $x_J:=1+(J-1)\ell$ for $1\le J\le N^{\mathrm{cell}}+1$. The physical cells and their site sets are
\begin{equation}\label{cells}
 \mathcal C_J:=\begin{cases}[x_J,x_{J+1}),&J<N^{\mathrm{cell}},\\
                             [x_{N^{\mathrm{cell}}},L],&J=N^{\mathrm{cell}},\end{cases}
 \qquad
 (\mathcal C_J)_\varepsilon:=\{i\in\Lambda_\varepsilon:X_i\in\mathcal C_J\}
 \quad(1\le J\le N^{\mathrm{cell}}).
\end{equation}
At an internal interface the site with macroscopic coordinate $x_{J+1}$ belongs to the cell on its right. The last cell contains the endpoint $L$ of the interval $\Lambda$. In particular, the sets $(\mathcal C_J)_\varepsilon$ are \emph{pairwise disjoint} and form a partition of the full microscopic lattice
\begin{equation}\label{partition}
 (\mathcal C_J)_\varepsilon\cap(\mathcal C_{J'})_\varepsilon=\varnothing
 \quad(J\ne J'),\qquad
 \bigsqcup_{J=1}^{N^{\mathrm{cell}}}(\mathcal C_J)_\varepsilon=\Lambda_\varepsilon .
\end{equation}

For $1\le K\le N^{\mathrm{cell}}$ and $1\le J\le N^{\mathrm{cell}}+1-K$ we define
\begin{equation}\label{core}
 \mathcal S_{K,J}:=\{J,\ldots,J+K-1\},\qquad
 \mathcal C_{K,J}:=\bigcup_{J'\in\mathcal S_{K,J}}\mathcal C_{J'} .
\end{equation}
\end{definition}

\paragraph{Notation.}
We use the following conventions for sites, cells and intervals.
\begin{itemize}[nosep,topsep=2pt,leftmargin=1.6em]
 \item $i,j,s$ for microscopic lattice sites.
 \item $J,J',Q$ for individual macroscopic cell indices.
 \item $I,S,Z$ for intervals of cell indices, such as $\mathcal S_{K,J}$ in~\eqref{core}.
 \item $K$ for the number of consecutive cells.
 \item $\alpha,\beta,\gamma,\zeta,\tau,\chi$ for pairs labeling intervals in the one-dimensional induction.
\end{itemize}

\paragraph{Distances and lengths.}
Hereafter we measure \emph{physical distance} and \emph{physical length} in the same unit as $|\Lambda|=d$. The \emph{microscopic lattice distance} counts bonds of physical length $\varepsilon$. Thus sites $i$ and $s$ are $|i-s|$ bonds apart and their physical distance is $|X_i-X_s|=\varepsilon|i-s|$. On the macroscopic lattice we specify an interval by its \emph{number of cells}. The $K$ indices in $\mathcal S_{K,J}$ label $K$ consecutive cells. The distance between the first and last cells is $K-1$ edges. For aligned cells the physical length of $\mathcal C_{K,J}$ is $K\ell$.

\begin{figure}[H]\centering
% Three cells, with 32 microscopic bonds per cell in the drawing.
\begin{tikzpicture}[x=.138cm,y=1.22cm,font=\small,line cap=round,line join=round,
   measure/.style={{Stealth[length=2mm,width=1.35mm]}-{Stealth[length=2mm,width=1.35mm]},line width=.6pt}]
  % Endpoints of the interval and its physical length.
  \foreach \x in {0,96}
    \draw[ink!65,thin] (\x,1.04)--(\x,2.14);
  \draw[measure,ink] (0,1.99)--node[fill=white,inner xsep=5pt] {$K\ell$} (96,1.99);
  \foreach \x in {32,64}
    \draw[rust!80,thin] (\x,1.04)--(\x,1.63);
  \draw[measure,rust] (32,1.42)--node[fill=white,inner xsep=4pt] {$\ell$} (64,1.42);
  % The three cells and their boundaries on the microscopic lattice.
  \foreach \x/\lab/\clr in {0/{J-1}/ink,32/J/rust,64/{J+1}/ink}{
    \fill[\clr!10] (\x,.26) rectangle (\x+32,1.00);
    \node[text=\clr] at (\x+16,.63) {$\mathcal C_{\lab}$};
  }
  \draw[ink,semithick] (0,.26) rectangle (96,1.00);
  \draw[rust,semithick] (32,.26) rectangle (64,1.00);
  \foreach \x/\lab in {0/{J-1},32/J,64/{J+1},96/{J+2}}{
    \draw[ink!70,thin] (\x,.26)--(\x,-.15);
    \node[below,inner sep=1pt] at (\x,-.18) {$x_{\lab}$};
  }
  \draw[ink!60,thin] (-4,0)--(100,0);
  \node[ink] at (-7,.04) {$\cdots$};
  \node[ink] at (103,.04) {$\cdots$};
  \foreach \x in {-4,...,100}
    \fill[ink] (\x,0) circle (.85pt);
  \foreach \x in {32,...,63} \fill[rust] (\x,0) circle (.85pt);
  % Enlarge precisely six sites, keeping the same orientation.
  \draw[rust!80,thin,rounded corners=.9pt] (44.25,-.11) rectangle (50.75,.11);
  \draw[ink!45,thin] (44.25,-.11)--(22.5,-1.27)
                     (50.75,-.11)--(72.5,-1.27);
  \draw[ink,line width=.6pt] (22.5,-1.27)--(72.5,-1.27);
  \foreach \x in {22.5,32.5,62.5,72.5}
    \fill[ink] (\x,-1.27) circle (1.7pt);
  \foreach \x/\lab in {42.5/i,52.5/{i+1}}{
    \draw[rust!75,thin] (\x,-1.14)--(\x,-.65);
    \fill[rust] (\x,-1.27) circle (2.1pt);
    \node[below,text=rust,inner sep=2pt] at (\x,-1.34) {$X_{\lab}$};
  }
  \draw[measure,rust] (42.5,-.80)--node[fill=white,inner sep=2pt] {$\varepsilon$} (52.5,-.80);
\end{tikzpicture}
\caption{Three consecutive aligned cells ($K=3$) span the physical distance $x_{J+2}-x_{J-1}=K\ell$. The dots mark microscopic sites, drawn here with $\ell/\varepsilon=32$. The enlarged view of six sites in $\mathcal C_J$ shows the mesh spacing $X_{i+1}-X_i=\varepsilon$.}\label{fig:scales}
\end{figure}
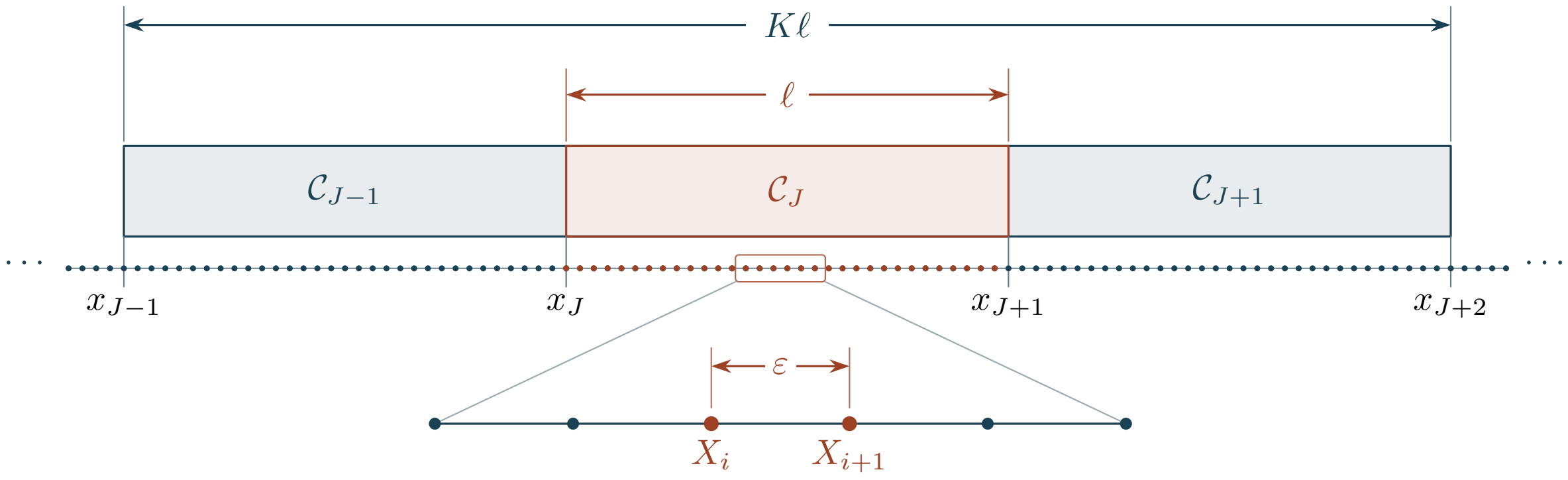

\endgroup
\newpage
\subsection{Decomposition of the bare interaction by macroscopic intervals}\label{sub:bin}
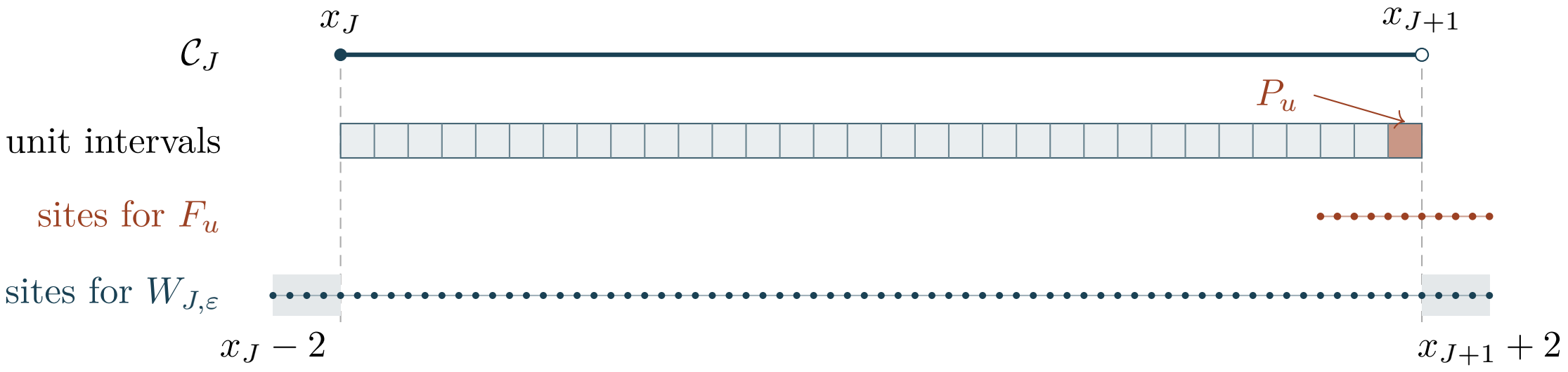
\begin{figure}[H]\centering
\begin{tikzpicture}[x=.318cm,y=.81cm,font=\small]
  \foreach \x in {0,32}
    \draw[gray!65,densely dashed] (\x,-.69)--(\x,2.52);
  \node[anchor=east] at(-3.1,2.42){$\mathcal C_J$};
  \draw[ink,very thick] (0,2.42)--(32,2.42);
  \fill[ink] (0,2.42) circle(1.7pt);
  \draw[ink,fill=white] (32,2.42) circle(1.7pt);
  \node[above] at(0,2.51){$x_J$};
  \node[above] at(32,2.51){$x_{J+1}$};

  \node[anchor=east] at(-3.1,1.43){unit intervals};
  \fill[ink!9] (0,1.22) rectangle (32,1.62);
  \fill[rust!55] (31,1.22) rectangle (32,1.62);
  \draw[ink!80] (0,1.22) rectangle (32,1.62);
  \foreach \k in {1,...,31} \draw[ink!65] (\k,1.22)--(\k,1.62);
  \node[left,inner sep=2pt,text=rust] at(28.6,1.95){$P_u$};
  \draw[->,rust] (28.8,1.95)--(31.5,1.64);

  \node[anchor=east,text=rust] at(-3.1,.54){sites for $F_u$};
  \draw[rust!50] (29,.54)--(34,.54);
  \foreach \i in {0,...,10}\fill[rust] ({29+\i/2},.54) circle(1.0pt);
  \node[anchor=east,text=ink] at(-3.1,-.38){sites for $W_{J,\varepsilon}$};
  \fill[ink!12] (-2,-.62) rectangle (0,-.14);
  \fill[ink!12] (32,-.62) rectangle (34,-.14);
  \draw[ink!40] (-2,-.38)--(34,-.38);
  \foreach \i in {0,...,72}\fill[ink] ({-2+\i/2},-.38) circle(.94pt);
  \node[below] at(-2,-.65){$x_J-2$};
  \node[below] at(34,-.65){$x_{J+1}+2$};
\end{tikzpicture}
\caption{Support bounds for the last unit interval $P_u$ in an interior cell $\mathcal C_J$, with $\ell=32$ and $\varepsilon=1/2$. The open circle excludes $x_{J+1}$ from the cell. The highlighted interval has $u=x_{J+1}-1$. The upper row of dots shows $(D_u)_\varepsilon$, which contains the support of $F_u$. The lower row bounds the support of $W_{J,\varepsilon}$. The shading marks the two additional physical units at each end.}\label{fig:bins}
\end{figure}

In the sum \eqref{latW} we write $s$ for the second site index. To localize the interaction, we hold $X_i$ fixed and first sum over $s$, allowing $X_s$ to lie on either side of $X_i$. For each integer $u$ with $1\le u<L$, we define $P_u:=[u,u+1)\cap\Lambda$, adding $L$ to the last interval. Each $P_u$ has physical length one. We set
\begin{equation}\label{bin}
 \begin{aligned}
 G_i&:=t\varepsilon^2\sum_{s=1}^n V(X_s-X_i)\mathcal P_\varepsilon(i,s),\\
 F_u&:=\sum_{i:\,X_i\in P_u}G_i .
 \end{aligned}
\end{equation}
Thus $G_i$ is the contribution to the interaction Hamiltonian associated with a single macroscopic position $X_i$ and $F_u$ collects those contributions over one unit interval. For the quartic interaction, summing $i$ over $(\mathcal C_J)_\varepsilon$ in~\eqref{latW} gives the cell contribution $W_{J,\varepsilon}$. With the normalization in~\eqref{generalH} we have
\begin{equation}\label{bareblocks}
 W_{J,\varepsilon}:=\varepsilon^2\sum_{i\in(\mathcal C_J)_\varepsilon}\sum_{s=1}^n
 V(X_s-X_i)\mathcal P_\varepsilon(i,s),\qquad
 V^{\mathrm{bare}}_{J,\varepsilon}:=\ell^{-1}W_{J,\varepsilon},
\end{equation}
where $W_{J,\varepsilon}$ is supported on the lattice sites whose macroscopic positions belong to
\[
 [x_J-2,x_{J+1}+2]\cap\Lambda .
\]
Indeed, as shown after~\eqref{ham}, each $G_i$ is supported within two physical units of $X_i$. Taking $X_i\in\mathcal C_J$ gives the stated interval. Figure~\ref{fig:bins} illustrates the enlargement of the support.

Since $\ell$ is an integer, the unit intervals $P_u$ contained in $\mathcal C_J$ partition that cell. Using $t\ell=\sqrt{t}$, we obtain
\begin{align}
 \sqrt{t} V^{\mathrm{bare}}_{J,\varepsilon}
 &=tW_{J,\varepsilon}
 =\sum_{i:\,X_i\in\mathcal C_J}G_i
 =\sum_{u:\,P_u\subseteq\mathcal C_J}F_u,\nonumber\\
 H^\Lambda_\varepsilon(t)&=H_{0,\Lambda,\varepsilon}
     +\sqrt{t}\sum_{J=1}^{N^{\mathrm{cell}}} V^{\mathrm{bare}}_{J,\varepsilon}.\label{coarseH}
\end{align}
Each index $i$ occurs in exactly one sum $F_u$, determined by $X_i\in P_u$. If $X_i$ coincides with an internal endpoint $u$, it belongs to $P_u$, the interval on the right. The position $X_n=L$ belongs to the last unit interval and the last cell. The sum over $s$ always runs over the entire chain. The support bound for general bare potentials is an assumption in Subsection~\ref{sub:results}.

\paragraph{Which cells contain the support of $F_u$?}
Since $G_i$ is supported within two physical units of $X_i$, we can bound the support of $F_u$ by extending $P_u$ by two physical units at each end. We define
\[
 D_u:=[u-2,u+3]\cap\Lambda,\qquad
 \mathcal J_u:=\{Q:(\mathcal C_Q)_\varepsilon\cap(D_u)_\varepsilon\ne\varnothing\}.
\]
It follows that
\[
 \operatorname{supp}F_u\ \subseteq\ (D_u)_\varepsilon
 \ \subseteq\ \bigcup_{Q\in\mathcal J_u}(\mathcal C_Q)_\varepsilon .
\]
Since $D_u$ has physical length at most five and successive cell interfaces are $\ell\ge32$ apart, $D_u$ can meet at most two adjacent cells. Thus $\mathcal J_u=\{Q\}$ if $(D_u)_\varepsilon\subseteq(\mathcal C_Q)_\varepsilon$, and $\mathcal J_u=\{Q,Q+1\}$ if $(D_u)_\varepsilon$ contains sites from both $\mathcal C_Q$ and $\mathcal C_{Q+1}$. Although $F_u$ and $F_{u+1}$ are sums over disjoint sets of indices $i$, their smeared fields may act on some of the same lattice sites.

For example, consider an internal interface at $x_{J+1}$ and take $u:=x_{J+1}-1$. Every $X_i\in P_u$ belongs to $\mathcal C_J$, while
$D_u=[x_{J+1}-3,x_{J+1}+2]\cap\Lambda$ also reaches into $\mathcal C_{J+1}$. In Figure~\ref{fig:bins} we compare the support bounds for $F_u$ and for the entire contribution $W_{J,\varepsilon}$ on the same axis.

\begin{lemma}[Norm bound of a block term]\label{bare}
Define the constants
\begin{equation}\label{bareconst}
 q:=3\|\eta\|_\infty^2,\qquad v_*:=3\|V\|_\infty,\qquad c_0:=11q^2v_* .
\end{equation}
For $\mathcal I\subseteq\Lambda$ let $\nu_\varepsilon(\mathcal I):=\varepsilon\,|\mathcal I_\varepsilon|$ be its lattice measure. The contribution to $tW_{\Lambda,\varepsilon}$ from the terms in \eqref{latW} with first position $X_i$ in $\mathcal I$ satisfies
\[
 \left\|\sum_{i:\,X_i\in\mathcal I}G_i\right\|
 \le c_0|t|\,\nu_\varepsilon(\mathcal I).
\]
In particular,
\[
 \|F_u\|\le2c_0|t|,\qquad
 \|V^{\mathrm{bare}}_{J,\varepsilon}\|\le c_0(1+\varepsilon/\ell)
\]
for the aligned cells.
\end{lemma}
\begin{proof}
By \eqref{samplebound}, each quartic monomial has norm at most $q^2$. The nine monomials with coefficient one and the two symmetrized terms in \eqref{poly} therefore give $\|\mathcal P_\varepsilon(i,s)\|\le11q^2$. Since $\varepsilon\sum_{s=1}^n|V(X_s-X_i)|\le v_*$, we have $\|G_i\|\le c_0|t|\varepsilon$. Summing over $i$ with $X_i\in\mathcal I$ gives the first bound. An interval of physical length $a$ contains at most $a/\varepsilon+1$ sites. Hence $\nu_\varepsilon(P_u)\le 1+\varepsilon$ and, for aligned cells, $\nu_\varepsilon(\mathcal C_J)\le\ell+\varepsilon$. The two remaining bounds follow from \eqref{bin} and \eqref{bareblocks}.
\end{proof}
\subsection{The cut bond and its mirror pairs}\label{foldsec}
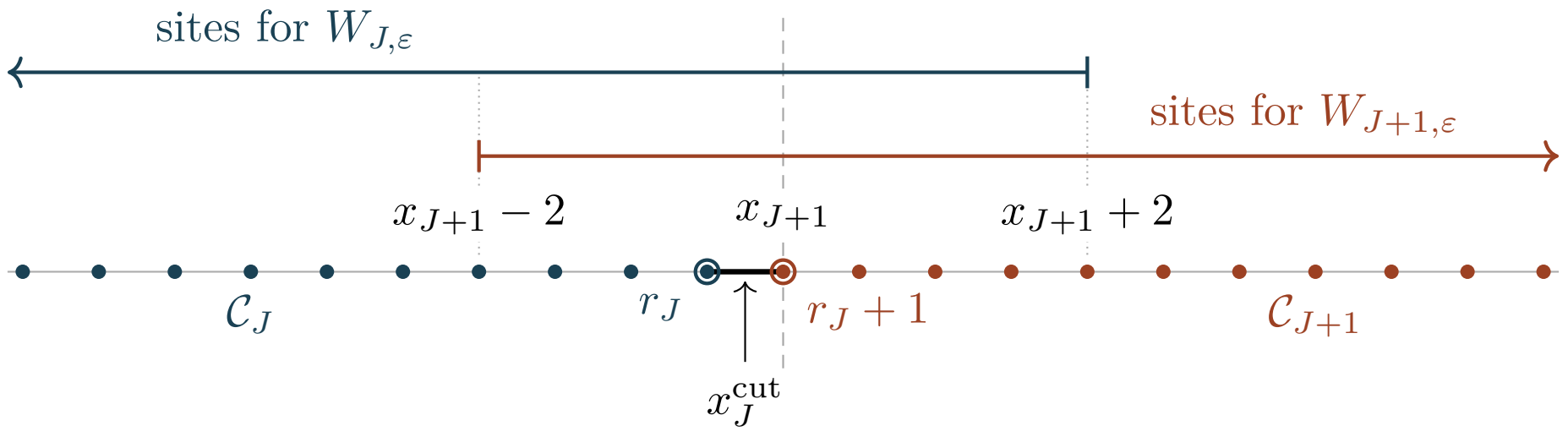
\begin{figure}[H]\centering
\begin{tikzpicture}[x=1.19cm,y=.83cm,font=\small]
  \draw[gray!70,densely dashed] (0,-.91)--(0,2.44);
  \draw[gray!65,densely dotted] (-2,.16)--(-2,1.89);
  \draw[gray!65,densely dotted] (2,.16)--(2,1.89);
  \draw[ink,thick,<-] (-5.1,1.88)--(2,1.88);
  \draw[ink,thick] (2,1.73)--(2,2.03);
  \node[above,text=ink] at(-3.27,1.89){sites for $W_{J,\varepsilon}$};
  \draw[rust,thick,->] (-2,1.09)--(5.1,1.09);
  \draw[rust,thick] (-2,.94)--(-2,1.24);
  \node[above,text=rust] at(3.43,1.10){sites for $W_{J+1,\varepsilon}$};

  \node[fill=white,inner sep=1.6pt] at(-2,.53){$x_{J+1}-2$};
  \node[fill=white,inner sep=1.6pt] at( 0,.53){$x_{J+1}$};
  \node[fill=white,inner sep=1.6pt] at( 2,.53){$x_{J+1}+2$};
  \draw[gray!65](-5.1,0)--(5.1,0);
  \draw[black,very thick](-.5,0)--(0,0);
  \foreach \i in {-10,...,-1} \fill[ink] ({\i/2},0) circle(1.6pt);
  \foreach \i in {0,...,10} \fill[rust] ({\i/2},0) circle(1.6pt);
  \draw[ink,thick](-.5,0) circle(2.6pt);
  \draw[rust,thick](0,0) circle(2.6pt);
  \node[below,text=ink] at(-3.5,-.06){$\mathcal C_J$};
  \node[below,text=rust] at(3.5,-.06){$\mathcal C_{J+1}$};
  \node[below left,text=ink] at(-.54,-.05){$r_J$};
  \node[below right,text=rust] at(.04,-.05){$r_J+1$};
  \draw[->](-.25,-.85)--(-.25,-.09);
  \node[below] at(-.25,-.84){$x_J^{\rm cut}$};
\end{tikzpicture}
\caption{The cut between two aligned cells for $\varepsilon=1/2$. The horizontal lines show the support bounds of the two cell contributions near the interface. The circled sites form the cut bond. Its right endpoint belongs to $\mathcal C_{J+1}$ and its midpoint lies half a mesh spacing to the left of $x_{J+1}$.}\label{fig:geometry}
\end{figure}

\paragraph{Position of the cut.}
We call $l_J:=\min (\mathcal C_J)_\varepsilon$ and $r_J:=\max (\mathcal C_J)_\varepsilon$ the leftmost and rightmost sites of cell $\mathcal C_J$, respectively. For $J<N^{\mathrm{cell}}$ the cut is the single microscopic bond $(r_J,r_J+1)$, with midpoint $x_J^{\rm cut}:=(X_{r_J}+X_{r_J+1})/2$. We have $r_J=J\ell/\varepsilon$ and
\[
 X_{r_J}=x_{J+1}-\varepsilon,\qquad X_{r_J+1}=x_{J+1},\qquad
 x_J^{\rm cut}=x_{J+1}-\varepsilon/2 .
\]
Figure~\ref{fig:geometry} locates the cut bond relative to the interface and the support bounds for the two neighboring cell contributions.

\begin{figure}[H]\centering
\begin{tikzpicture}[x=.87cm,y=.75cm,font=\small]
\fill[ink!8](-5.3,-.48)rectangle(0,.15);
\fill[rust!9](0,-.48)rectangle(5.3,.15);
\draw[gray] (-5.2,0)--(5.2,0);
\draw[gray,dashed](0,-.55)--(0,2.4);
\foreach \p in {0,1,2,3,4}{
 \pgfmathsetmacro{\xx}{\p+.5}
 \pgfmathsetmacro{\yy}{.46+.53*\p}
 \draw[ink,semithick](-\xx,.07)..controls(-\xx,\yy)and(\xx,\yy)..(\xx,.07);
 \fill[ink](-\xx,0)circle(2.1pt);
 \fill[rust](\xx,0)circle(2.1pt);
}
\node[below] at(-.5,-.05){$r_J$};\node[below] at(.5,-.05){$r_J+1$};
\node[below] at(-4.5,-.05){$r_J-m$};\node[below] at(4.5,-.05){$r_J+1+m$};
\node[below,text=ink] at(-2.2,-.55){$\mathcal C_J$};\node[below,text=rust] at(2.2,-.55){$\mathcal C_{J+1}$};
\node[above,fill=white,inner sep=2pt] at(0,2.05){cut at $x_J^{\rm cut}$};
\end{tikzpicture}
\caption{Rotation across the bond $(r_J,r_J+1)$, with $\ell=32$, $\varepsilon=1$ and $m=4$. The innermost arc pairs the two sites of the cut at angle $\pi/4$. The angles decrease outwards to zero on the last pair. In the new coordinates $v_{r_J}=(u_{r_J}+u_{r_J+1})/\sqrt2$ and $v_{r_J+1}=(u_{r_J+1}-u_{r_J})/\sqrt2$. Only the difference contributes to the central bond, which explains the last term of \eqref{Aj}.}\label{fig:fold}
\end{figure}
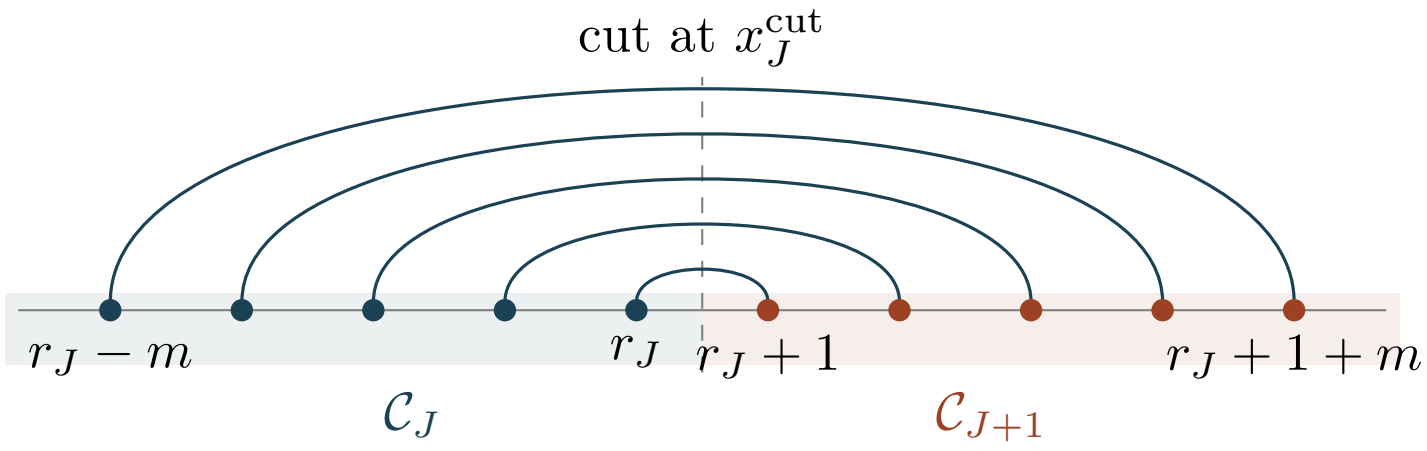

\begin{definition}[Rotation across an internal bond]\label{def:fold}
At each cut we rotate $m$ pairs of sites in the interval $[x_J^{\rm cut}-m\varepsilon,x_J^{\rm cut}+m\varepsilon]$. The number of pairs and the physical half-width $m\varepsilon$ satisfy
\begin{equation}\label{width}
 m:=\left\lfloor\frac{\ell}{8\varepsilon}\right\rfloor,\qquad
 \ell/16\le m\varepsilon\le\ell/8 .
\end{equation}
We group the mirror sites at equal distance from the internal cut $x_J^{\rm cut}$ into column vectors. For $0\le p\le m$ we define
\begin{align}
 \mathbf v_p&:=(v_{r_J-p},v_{r_J+1+p})^{\mathsf T},&
 \theta_p&:=\tfrac\pi4(1-p/m),\nonumber\\
 R_p&:=\begin{pmatrix}\cos\theta_p&-\sin\theta_p\\
                        \sin\theta_p&\cos\theta_p\end{pmatrix},&
 \mathbf u_p&:=R_p\mathbf v_p .\label{rotation}
\end{align}
At cut $J$ the components of $\mathbf u_p$ occupy sites $r_J-p$ and $r_J+1+p$. We leave all other site values fixed. This defines the rotation for each fermion species,
\[
 \mathcal R\colon\mathbb C^n\longrightarrow\mathbb C^n,
 \qquad v\longmapsto u:=\mathcal Rv .
\]
\end{definition}
Since $R_m=1$, the outermost pair is fixed. Exactly $m$ sites on each side, hence $2m$ sites per cut, participate in a nontrivial rotation. The collars are disjoint, and the orthogonality of each $R_p$ gives unitarity of $\mathcal R$. At the central pair the angle is $\pi/4$. The new variables are the sum and the difference, divided by $\sqrt2$, and the energy of the cut bond becomes
\begin{equation}\label{central}
 \frac{|u_{r_J+1}-u_{r_J}|^2}{2\varepsilon^2}=\frac{|v_{r_J+1}|^2}{\varepsilon^2}.
\end{equation}
This positive term is now entirely in the cell on the right. Figure~\ref{fig:fold} shows how the rotation returns to the identity away from the cut.

\subsection{The cell energy and the kinetic correction}\label{sub:kinetic}
For a vector $v$ on the sites of $\mathcal C_J$ we define the quadratic form for a single fermion species
\begin{align}
 \langle v,h_J v\rangle:={}&\sum_{i=l_J}^{r_J}|v_i|^2+
 \frac{1}{2\varepsilon^2}\sum_{i=l_J}^{r_J-1}|v_{i+1}-v_i|^2\nonumber\\
 &+\frac{\sigma_-\mathbf1_{J=1}|v_{l_J}|^2+\sigma_+\mathbf1_{J=N^{\mathrm{cell}}}|v_{r_J}|^2}{2\varepsilon^2}
 +\frac{\mathbf1_{J>1}|v_{l_J}|^2}{\varepsilon^2},
 \qquad \mathfrak{H}_J:=\dG(h_J\oplus h_J).\label{Aj}
\end{align}
The terms with $\sigma_-$ and $\sigma_+$ come from sites $1$ and $n$. At an endpoint with a combinatorial boundary condition the corresponding term vanishes. The last term comes from the bond at the \emph{internal} cut to the left of cell $J$ after the rotation, as in \eqref{central}, and is independent of the boundary conditions. In all cases $h_J\ge1$ and $\mathfrak{H}_J\ge N_J$, where $N_J:=N((\mathcal C_J)_\varepsilon)$. The dependence on $\varepsilon$ and $\boldsymbol{\sigma}$ is understood.

\begin{lemma}[The two-cell kinetic correction]\label{fold}
For the cut following cell $J$ we define the operator $z_J$ by polarization of
\begin{equation}\label{bj}
 \langle v,z_J v\rangle:=
 \frac1{2\varepsilon^2}\sum_{p=0}^{m-1}
 \left(\|R_{p+1}\mathbf v_{p+1}-R_p\mathbf v_p\|^2-\|\mathbf v_{p+1}-\mathbf v_p\|^2\right).
\end{equation}
For all four choices of boundary conditions at the endpoints, $\mathcal R^* h_\varepsilon\mathcal R=\bigoplus_J h_J+\sum_{J<N^{\mathrm{cell}}}z_J$ and
\[
 -\gamma_{m\varepsilon}(h_J\oplus h_{J+1})\le z_J\le\gamma_{m\varepsilon}(h_J\oplus h_{J+1}),
 \qquad \gamma_{m\varepsilon}:=\frac{\pi}{4\sqrt2\,m\varepsilon}+\frac{\pi^2}{32 (m\varepsilon)^2}.
\]
\end{lemma}
\noindent\emph{Proof.} See Appendix~\ref{app:fold}.

\begin{remark*}[The role of the mass term]
The presence of the mass term, i.e., the first term on the right-hand side of~\eqref{Aj}, plays a crucial role in obtaining the relative form bound of Lemma~\ref{fold}. As shown in Appendix~\ref{app:fold}, the variation of the rotation angle gives rise to terms involving both the values of the wave function on the rotated sites and its nearest-neighbor differences. In the reference kinetic energy of the two cells, the mass term controls the squared norm of the wave function on the rotated sites, while the bond terms control the squared norm of its discrete gradient within each cell. The resulting relative form bound is of order $(m\varepsilon)^{-1}$ as $m\varepsilon\to\infty$, with a constant independent of $\varepsilon$ and $\ell$.
\end{remark*}

\subsection{The choice of the rotation width around the cuts}\label{sub:width}
A rotation through an angle $\vartheta$ differs from the identity by $2|\sin(\vartheta/2)|\le|\vartheta|$ in operator norm. By \eqref{rotation}, for $0\le p<m$ the rotations of consecutive pairs satisfy
\begin{equation}\label{slope}
 \|1-R_{p+1}^*R_p\|\le |\theta_{p+1}-\theta_p|
 =\frac{\pi}{4m}.
\end{equation}
The discrete gradient divides the angular change between successive mirror pairs by the mesh spacing $\varepsilon$. Hence \eqref{slope} gives the angular derivative per unit of physical distance from the cut, with magnitude $\pi/(4m\varepsilon)$. If $m$ were kept fixed as $\varepsilon\downarrow0$, the bound on the kinetic correction would diverge. At fixed physical half-width $m\varepsilon$, both the cross term of order $(m\varepsilon)^{-1}$ and the square term of order $(m\varepsilon)^{-2}$ stay uniform in the mesh.

To see the dependence on $t$, first regard the cell length as a free parameter. By Lemma~\ref{bare}, the interaction energy collected over one cell is $O_{\eta,V}(t(\ell+\varepsilon))$ in operator norm. A fixed fraction of that length can be used for the collar while keeping neighboring collars disjoint. With $m\varepsilon\asymp\ell$, Lemma~\ref{fold} then gives a kinetic correction of order $\ell^{-1}+\ell^{-2}$ in relative form norm. The two leading contributions balance when
\begin{equation}\label{balance}
 \ell^{-1}=t\ell,\qquad
 \ell=t^{-1/2},\qquad m\asymp\frac{1}{\varepsilon\sqrt{t}} .
\end{equation}
Both perturbations entering the induction in Section~\ref{ind} are therefore $O_{\eta,V}(\sqrt t)$. The factor $1/8$ in \eqref{width} keeps adjacent collars disjoint. Given any $\delta>0$, Lemma~\ref{fold} shows that $\gamma_{m\varepsilon}\le\delta$ once $m\varepsilon$ is large enough. With $m\varepsilon\asymp\ell$, both bounds tend to zero at the same rate as $t\downarrow0$.

\clearpage
\begingroup
\section{The rotated Hamiltonian}\label{initialsec}
In Subsection~\ref{sub:foldedpot} we conjugate \eqref{generalH} by the Fock lift of the rotation. The reference kinetic operators $\mathfrak H_J$ annihilate the vacuum and commute with its projection. In Subsection~\ref{sub:foldedbound} we localize each initial potential on at most three consecutive cells and bound its weighted norm uniformly in $\varepsilon$ and $L$. In Section~\ref{single} we use these estimates for one local Lie--Schwinger conjugation and in Section~\ref{ind} we iterate the conjugations according to the ordering described in Definition~\ref{def:interval-order}.

\subsection{The initial effective potentials}\label{sub:foldedpot}
Let $D:=\Gamma(\mathcal R\oplus\mathcal R)$ be the Fock lift that fixes $\Om$ and applies $\mathcal R$ to each particle or hole. In field variables, $D$ implements a number-preserving Bogoliubov transformation. For each cut $J$ and $0\le p<m$, let $i:=r_J-p$ and $j:=r_J+1+p$ be the two microscopic site indices of a mirror pair. The annihilation and creation operators for particles transform as
\[
 D^*\binom{a_i}{a_j}D=R_p\binom{a_i}{a_j},
 \qquad
 D^*\binom{a_i^*}{a_j^*}D=R_p\binom{a_i^*}{a_j^*},
 \qquad
 R_p=\begin{pmatrix}\cos\theta_p&-\sin\theta_p\\
                      \sin\theta_p&\cos\theta_p\end{pmatrix},
\]
with $\theta_p=\tfrac{\pi}{4}(1-p/m)$ as in \eqref{rotation}. The same formulas hold for the hole fields $b_i,b_j$ and their adjoints. Indeed, $D^*a(f)D=a(\mathcal R^*f)$ gives $D^*a_i D=\cos\theta_p\,a_i-\sin\theta_p\,a_j$ for $f=e_i$. Taking adjoints gives the same real coefficients for the creation operators. The inverse conjugation $D(\,\cdot\,)D^*$ uses $R_p^{\mathsf T}$. Equivalently, the unitary operator $D$ reads
\begin{equation}\label{Dexp}
 D=\exp\!\left[
 \sum_{J=1}^{N^{\mathrm{cell}}-1}\sum_{p=0}^{m-1}\theta_p
 \bigl(a_j^*a_i-a_i^*a_j+b_j^*b_i-b_i^*b_j\bigr)
 \right],
\end{equation}
where $i=r_J-p$ and $j=r_J+1+p$ in each summand. On the one-particle space the generator for a pair has matrix $\left(\begin{smallmatrix}0&-\theta_p\\ \theta_p&0\end{smallmatrix}\right)$ in the ordered basis $(e_i,e_j)$. Its exponential is $R_p$. The quadratic operator in the exponent (see \eqref{Dexp}) is the sum of the second quantizations of these generators over all pairs and both fermion species. It annihilates $\Om$ and preserves $N_\phi$ and $N_\psi$. Conjugation by $D$ takes annihilation operators to linear combinations of annihilation operators of the same fermion species, and likewise for creation operators. At the cut itself ($p=0$) we obtain $D^*(a_{r_J+1}-a_{r_J})D=\sqrt{2}\,a_{r_J+1}$, the field version of the crossing-bond identity \eqref{central}.

\paragraph{Assignment of the initial effective potentials.}
For each $J$ we assign $D^*V^{\mathrm{bare}}_{J,\varepsilon}D$ to the interval labeled by the pair $\beta_J$, where
\begin{equation}\label{siglabel}
 p_J:=\max\{1,J-1\},\qquad q_J:=\min\{N^{\mathrm{cell}},J+1\},
 \qquad \beta_J:=(q_J-p_J+1,p_J).
\end{equation}
Recall that, according to~\eqref{core}, the pair $\beta=(K,Q)$ labels an interval of $K$ consecutive cells starting with the cell $\mathcal C_Q$. We write $\mathcal S_\beta:=\mathcal S_{K,Q}$. Hence the pair $\beta_J$ defined in~\eqref{siglabel} labels the interval
\[
 \mathcal S_{\beta_J}=\mathcal S_{q_J-p_J+1,p_J}=\{p_J,\ldots,q_J\}.
\]
For $1<J<N^{\mathrm{cell}}$, this interval consists of the three cell indices $J-1,J,J+1$, corresponding to a physical length $3\ell$ for aligned cells. If $\mathcal C_J$ is the cell next to an endpoint of the chain, we include it and its only neighbor, if one exists. For a chain of one cell, $\beta_1=(1,1)$. As proved in Lemma~\ref{lem:support} below, the rotated bare potential $D^*V^{\mathrm{bare}}_{J,\varepsilon}D$ acts only on the Fock factors associated with the cells indexed by $\mathcal S_{\beta_J}$.

The auxiliary symbol $o$ denotes the initial step after implementing the rotation $D$. For each $\beta=(K,Q)$ we define the kinetic correction $L_\beta$ and the initial effective potential $\Phi_\beta^{(o)}$ by
\begin{equation}\label{geninit}
 \begin{aligned}
 L_{K,Q}&:=
  \begin{cases}
   \dG(z_Q\oplus z_Q),&K=2,\\
   0,&K\ne2,
  \end{cases}\\
 \Phi_\beta^{(o)}&:=L_\beta+
 \sqrt{t}
 \sum_{J:\,\beta_J=\beta}D^*V^{\mathrm{bare}}_{J,\varepsilon}D .
 \end{aligned}
\end{equation}
We use~\eqref{geninit} throughout the proof of Theorem~\ref{indthm}. For the quartic interaction, grouping terms by cell in~\eqref{coarseH} gives $V^{\mathrm{bare}}_{J,\varepsilon}=\ell^{-1}W_{J,\varepsilon}$ and the coefficient $t\ell=\sqrt t$.

\setlength{\abovedisplayskip}{5pt plus 1pt minus 1.5pt}
\setlength{\belowdisplayskip}{5pt plus 1pt minus 1.5pt}
\setlength{\abovedisplayshortskip}{1pt plus 1pt}
\setlength{\belowdisplayshortskip}{3pt plus 1pt minus 1pt}
For fixed $\beta$, the sum in~\eqref{geninit} runs over the cell indices $J$ satisfying $\beta_J=\beta$. Thus, when we sum over all labels $\beta$, each rotated bare potential $D^*V^{\mathrm{bare}}_{J,\varepsilon}D$ occurs exactly once, in $\Phi_{\beta_J}^{(o)}$. The kinetic correction at cut $Q$ occurs only in $\Phi_{2,Q}^{(o)}$. Lemma~\ref{fold} therefore gives
\begin{equation}\label{initialH}
 K_{\Lambda,\varepsilon}^{(o)}
 :=D^*H^\Lambda_{\varepsilon,\mathrm{bare}}(t)D
 =\sum_{J'=1}^{N^{\mathrm{cell}}}\mathfrak H_{J'}
      +\sum_{K,Q}\Phi_{K,Q}^{(o)} .
\end{equation}
The second sum in~\eqref{initialH} runs over all labels $(K,Q)$ in~\eqref{core}, with $1\le K\le N^{\mathrm{cell}}$ and $1\le Q\le N^{\mathrm{cell}}+1-K$. By Lemma~\ref{lem:support} below, the initial potentials vanish for $K\ge4$.

\subsection{Support and relative form bounds for the initial potentials}\label{sub:foldedbound}
By \eqref{partition}, the full Fock space is the tensor product of the cell Fock spaces in left-to-right order. For a set $S$ of consecutive cell indices we define
\begin{equation}\label{norm}
 \mathfrak{H}_S:=\sum_{J'\in S}\mathfrak{H}_{J'},\quad T_S:=1+\mathfrak{H}_S,\quad
 \wt{Y}{S}:=\|T_S^{-1/2}Y T_S^{-1/2}\|.
\end{equation}
For $S=\mathcal S_{K,Q}$ we also use $(K,Q)$ as the subscript. For self-adjoint $Y$, $\wt{Y}{S}\le v$ means $-v T_S\le Y\le v T_S$.
In the left-to-right ordering of the Fock spaces associated with the sites, each field in $S$ picks up a sign $(-1)^{n_{<S}}$ from passing the $n_{<S}$ occupied particle and hole modes to the left of $S$. For a product of $2n_f$ fields the resulting sign is $(-1)^{2n_f n_{<S}}=1$. Thus, by linearity, every even CAR operator $Y$ supported in $S$ has the form
\begin{equation}\label{even-tensor-support}
 Y=\one_{<S}\otimes Y_S\otimes\one_{>S},
\end{equation}
where $Y_S$ acts on the Fock space associated with the interval $S$. Extending an operator to a larger interval $Z$ gives $\wt{Y}{Z}\le\wt{Y}{S}$ since $\mathfrak{H}_Z\ge \mathfrak{H}_S$.

\begin{lemma}[Support of the initial effective potentials]\label{lem:support}
The operator $D^*V^{\mathrm{bare}}_{J,\varepsilon}D$ acts only on the factors indexed by $\mathcal S_{\beta_J}$, and $\dG(z_Q\oplus z_Q)$ only on factors $Q,Q+1$. For $S:=\mathcal S_{K,Q}$ let $\Phi_{K,Q,\mathrm{loc}}^{(o)}$ denote the unique operator on the Fock space associated with $S$ such that
\[
 \Phi_{K,Q}^{(o)}
 =\one_{<S}\otimes\Phi_{K,Q,\mathrm{loc}}^{(o)}\otimes\one_{>S}.
\]
Thus $\Phi_{K,Q,\mathrm{loc}}^{(o)}$ is the operator $Y_S$ in~\eqref{even-tensor-support} for $Y=\Phi_{K,Q}^{(o)}$. For $K\ge4$ we have $\Phi_{K,Q}^{(o)}=0$.
\end{lemma}
\begin{proof}
\emph{General potentials.}
By Definition~\ref{def:fold} in Section~\ref{geom}, the sites $r_Q-p$ and $r_Q+1+p$, $0\le p<m$, are \emph{mirror partners} at equal distances on opposite sides of cut $Q$. The support of $V^{\mathrm{bare}}_{J,\varepsilon}$ extends at most two physical units beyond $\mathcal C_J$. All cuts except those bordering $\mathcal C_J$ lie at distance at least $\ell-2-\varepsilon>m\varepsilon$ from this support. Hence $D$ can mix a site in the support only with a mirror partner in a cell indexed by $\mathcal S_{\beta_J}$.

The particle number operator $n_i^a:=a_i^*a_i$ projects onto the subspace in which the particle mode at site $i$ is occupied. Consider $n_{l_J}^a n_{r_J}^a$ at the leftmost and rightmost sites of an interior cell $\mathcal C_J$. The rotation angle at both cuts is $\pi/4$ for $p=0$, so
\[
 D^*a_{l_J}D=\frac{a_{l_J-1}+a_{l_J}}{\sqrt2},
 \qquad D^*a_{r_J}D=\frac{a_{r_J}-a_{r_J+1}}{\sqrt2}.
\]
The expansion of $D^*n_{l_J}^a n_{r_J}^aD$ contains both $\tfrac14 n_{l_J-1}^a n_{r_J+1}^a$ and $\tfrac14 n_{l_J}^a n_{r_J}^a$. Thus the rotated operator acts nontrivially on all three cells $J-1,J,J+1$.

\emph{Kinetic correction.}
Every pair in~\eqref{bj}, including the fixed outer pair, lies in $(\mathcal C_{2,Q})_\varepsilon=(\mathcal C_Q)_\varepsilon\cup(\mathcal C_{Q+1})_\varepsilon$. With $(z_Q)_{ij}:=\langle e_i,z_Q e_j\rangle$ we obtain
\[
 \dG(z_Q\oplus z_Q)=
 \sum_{i,j\in (\mathcal C_{2,Q})_\varepsilon}(z_Q)_{ij}(a_i^*a_j+b_i^*b_j).
\]
This operator is even and supported on these two cells. Applying~\eqref{even-tensor-support} to~\eqref{geninit} gives the stated factorization. For $K\ge4$ the sum in~\eqref{geninit} is empty since $|\mathcal S_{\beta_J}|\le3$, and $L_{K,Q}=0$.
\end{proof}

\paragraph{Uniform bound.}
Fix $\beta=(K,Q)$ and set $S:=\mathcal S_\beta$. Since $\beta_J=\beta$ implies $J\in S$ and $|S|\le3$, at most three bare potentials contribute to the potential carrying the label $\beta$ in~\eqref{geninit}. Thus
\begin{equation}\label{small}
 \wt{\Phi_\beta^{(o)}}{S}\le \gamma_{m\varepsilon}+3\mathcal{V}\sqrt{t} .
\end{equation}
Since $T_S\ge1$ and $D$ is unitary, each term $\sqrt{t} D^*V^{\mathrm{bare}}_{J,\varepsilon}D$ has weighted norm at most $\mathcal{V}\sqrt{t}$ by \eqref{generalassumptions}. For $K=2$, Lemma~\ref{fold} and second quantization give $-\gamma_{m\varepsilon}\mathfrak H_S\le L_\beta\le\gamma_{m\varepsilon}\mathfrak H_S$, so $\wt{L_\beta}{S}\le\gamma_{m\varepsilon}$. For a one-cell chain the kinetic correction vanishes and we can omit $\gamma_{m\varepsilon}$ in~\eqref{small}. At every cut $m\varepsilon\ge\ell/16$ by~\eqref{width}. Thus \eqref{small} is $O(\sqrt t)$ uniformly in $\varepsilon$, $L$ and the endpoint conditions.

\setlength{\abovedisplayskip}{4pt plus 1pt minus 1.5pt}
\setlength{\belowdisplayskip}{4pt plus 1pt minus 1.5pt}
\setlength{\abovedisplayshortskip}{1pt plus 1pt}
\setlength{\belowdisplayshortskip}{3pt plus 1pt minus 1pt}
\section{One local conjugation and a local gap estimate}\label{single}
For $S:=\mathcal S_{K,J}$, let $\Om_S$ be the normalized Fock vacuum associated with the cells indexed by $S$, and define
\[
 P_S:=|\Om_S\rangle\langle\Om_S|,\qquad P_S^\perp:=\one-P_S.
\]
Since $D\Om=\Om$, the global vacuum is unchanged by the rotation and admits the same factorization into the local Fock vacuum vectors associated with the disjoint cells. We extend both projections by the identity on the tensor factors associated with the complement of $S$. On the sites of the cells indexed by $S$ these are precisely $P^{(-)}((\mathcal C_{K,J})_\varepsilon)$ and $P^{(+)}((\mathcal C_{K,J})_\varepsilon)$ from \eqref{vac:local}. Locally $P_S$ is rank one.

Recall that $I$ denotes an interval of cell indices and $J'$ a single cell index. Each $\mathfrak H_{J'}$ in~\eqref{Aj} annihilates the vacuum of its cell, so $\mathfrak H_S\Om_S=0$. Since $\mathfrak H_{J'}\ge N_{J'}$ for each $J'\in S$, we also have
\[
 \mathfrak H_S\ge \sum_{J'\in S}N_{J'}\ge P_S^\perp .
\]

In Lemma~\ref{center} we bound each block-diagonalized interaction term, after subtracting its vacuum expectation, in terms of the reference kinetic operators associated with its support. In the inductive proof of Theorem~\ref{indthm}, we apply Lemma~\ref{center} to the effective potentials associated with the strict subintervals of $\mathcal S_\alpha$. By summing the resulting bounds and exploiting the inductive hypotheses, we obtain the two form bounds on $G_\alpha-E_\alpha$ in~\eqref{relG} required to apply Lemma~\ref{one}. The latter provides the local gap estimate and the unitary conjugation needed to implement the next block-diagonalization step.

\begin{lemma}[Local form bound]\label{center}
If a self-adjoint operator $V$ supported on an interval $I$ commutes with $P_I$, put $\omega:=\langle\Om_I,V\Om_I\rangle$ and $v:=\wt{V}{I}$, where $\wt{\cdot}{I}$ is defined in Subsection~\ref{sub:foldedbound}. Then
\[
 -3v \mathfrak{H}_I\le V-\omega\one\le3v \mathfrak{H}_I .
\]
\end{lemma}
\begin{proof}
By the definition of the weighted norm in \eqref{norm}, for every vector $\varphi$ we have
\begin{equation}\label{center:weighted}
 \begin{aligned}
 \bigl|\langle\varphi,V\varphi\rangle\bigr|
 &=\bigl|\bigl\langle T_I^{1/2}\varphi,
   (T_I^{-1/2}VT_I^{-1/2})T_I^{1/2}\varphi\bigr\rangle\bigr|\\
 &\le v\|T_I^{1/2}\varphi\|^2
  =v\langle\varphi,\mathfrak H_I\varphi\rangle+v\|\varphi\|^2 .
 \end{aligned}
\end{equation}
Taking $\varphi=\Om_I$ gives $|\omega|\le v$ since $\mathfrak H_I\Om_I=0$. As $P_I$ has rank one locally and commutes with $V$, we have $VP_I=P_I V=\omega P_I$. Hence $V-\omega\one=P_I^\perp(V-\omega\one)P_I^\perp$. By the triangle inequality, \eqref{center:weighted} with $\varphi=(1-P_I)\psi$ and the bound $|\omega|\le v$ give
\begin{equation}\label{center:projected}
 \begin{aligned}
 \bigl|\langle\psi,(V-\omega\one)\psi\rangle\bigr|
 &\le v\big\langle(1-P_I)\psi,(\mathfrak H_I+2\one)(1-P_I)\psi\big\rangle\\
 &\le 3v\langle\psi,\mathfrak H_I\psi\rangle .
 \end{aligned}
\end{equation}
The last inequality follows from $\mathfrak H_I P_I=0$ and $\mathfrak H_I\ge 1-P_I$.
\end{proof}

\newpage
\setlength{\abovedisplayskip}{6pt plus 1pt minus 1.5pt}
\setlength{\belowdisplayskip}{6pt plus 1pt minus 1.5pt}
\setlength{\abovedisplayshortskip}{2pt plus 1pt}
\setlength{\belowdisplayshortskip}{4pt plus 1pt minus 1pt}
\noindent\emph{Remark.} In Section~\ref{ind} we consider the block-diagonalized potentials $V_I$ associated with the strict subintervals $I\subsetneq S$. We write $v_I:=\wt{V_I}{I}$ and $\omega_I:=\langle\Om_I,V_I\Om_I\rangle$. From Lemma~\ref{center} above we have
\[
 -3\sum_{I\subsetneq S}v_I\mathfrak H_I \le \sum_{I\subsetneq S}(V_I-\omega_I\one) \le 3\sum_{I\subsetneq S}v_I\mathfrak H_I .
\]
Using the definition $\mathfrak H_I:=\sum_{J'\in I}\mathfrak H_{J'}$ in \eqref{norm} and interchanging the two finite sums, we get
\[
 3\sum_{I\subsetneq S}v_I\mathfrak H_I
 =3\sum_{I\subsetneq S}\sum_{J'\in I}v_I\mathfrak H_{J'}
 =\sum_{J'\in S}\left(3\sum_{\substack{I\subsetneq S\\ J'\in I}}v_I\right)\mathfrak H_{J'} .
\]
A fixed cell $J'$ belongs to at most $k'+1$ intervals with $k'$ edges. With $a,c$ as in Section~\ref{ind}, the inductive bound $v_I\le 2ca\,2^{-k'}$ therefore bounds the coefficient of $\mathfrak H_{J'}$ by
\[
 6ca\sum_{k'\ge0}(k'+1)2^{-k'}=24ca .
\]
This bound is independent of the chain length and gives \eqref{relG}. See an analogous estimate in~\cite{dfpr}.

\begin{lemma}[Local Lie--Schwinger conjugation]\label{one}
On one interval $S$ write $\mathfrak{H}:=\mathfrak{H}_S$, $T:=T_S=1+\mathfrak{H}$, $P:=P_S$, $P^\perp:=1-P$. The range $\operatorname{Ran}P^\perp$ is the orthogonal complement of $\Om_S$ in the Fock space associated with the interval $S$. Let $G$ be self-adjoint with $G\Om_S=E\Om_S$, where $E:=\langle\Om_S,G\Om_S\rangle$, and
\[
 \tfrac34 \mathfrak{H}\le G-E\le\tfrac54 \mathfrak{H} .
\]
For a self-adjoint operator $W$ put $v:=\wt{W}{S}\le1/64$. Then $G+W$ has a simple ground state with positive overlap with $\Om_S$ after a phase choice, and a gap at least $1/2$. There is a unitary $U$ on $S$ taking that ground state vector to $\Om_S$ such that the operator
\begin{equation}\label{local:Y}
 Y:=U(G+W)U^*-G
\end{equation}
commutes with $P$ and satisfies $\wt{Y}{S}\le c_{\mathrm{LS}} v$. If $\mathfrak L$ is any self-adjoint operator supported on an interval $I$, and $Z$ is an interval containing $S$ and $I$, then
\begin{equation}\label{hook}
 \wt{U\mathfrak L U^*-\mathfrak L}{Z}\le c_{\mathrm{LS}} v\,\wt{\mathfrak L}{I}.
\end{equation}
Here and below we take $c_{\mathrm{LS}}:=128$.
\end{lemma}
\begin{proof}
We subtract $E$ and define $L_0:=G-E+W$. By the definition of $v=\wt{W}{S}$ we have $-vT\le W\le vT$. Combining the lower bound with $G-E\ge\tfrac34\mathfrak H$ gives
\begin{equation}\label{local:L0-lower}
 L_0\ge(\tfrac34-v)\mathfrak H-v .
\end{equation}
This gives $e:=\min\sigma(L_0)\ge-v$ since $\mathfrak H\ge0$ and $v\le1/64$. The vacuum trial state gives $e\le\langle\Om_S,L_0\Om_S\rangle\le v$. For every unit vector $\psi\perp\Om_S$ we have $\langle\psi,\mathfrak H\psi\rangle\ge1$ since $\mathfrak H\ge P^\perp$. Hence, since by assumption $v\le 1/64$,
\begin{equation}\label{local:orthogonal-energy}
 \langle\psi,L_0\psi\rangle\ge\tfrac34-2v>v\ge e .
\end{equation}
If a normalized ground state vector $\Psi$ were orthogonal to $\Om_S$, then \eqref{local:orthogonal-energy} with $\psi=\Psi$ would give $e=\langle\Psi,L_0\Psi\rangle>e$, a contradiction. Thus every ground state vector has nonzero overlap with $\Om_S$.

To prove simplicity, suppose that $\Psi_1$ and $\Psi_2$ are two linearly independent ground state vectors and set $c_a:=\langle\Om_S,\Psi_a\rangle$ for $a=1,2$. Since $c_1,c_2\ne0$, the vector
\[
 \widetilde\Psi:=c_2\Psi_1-c_1\Psi_2
\]
is nonzero. It is a ground state vector since $L_0\widetilde\Psi=e\widetilde\Psi$, yet $\langle\Om_S,\widetilde\Psi\rangle=c_2c_1-c_1c_2=0$. This contradiction proves that $e$ is simple.

\newpage
We use \eqref{local:orthogonal-energy} once more to estimate the gap by the min--max principle. The span of orthonormal eigenvectors for the two lowest eigenvalues of $L_0$ contains a unit vector orthogonal to $\Om_S$. The expectation value of $L_0$ in this vector is a convex combination of $e$ and $E_1(L_0)$ and is therefore at most $E_1(L_0)$. Thus
\[
 E_1(L_0)\ge\min_{\substack{\psi\perp\Om_S\\\|\psi\|=1}}
 \langle\psi,L_0\psi\rangle\ge\tfrac34-2v,\qquad
 \gap(G+W)=E_1(L_0)-e\ge\tfrac34-3v>\tfrac12 .
\]
\setlength{\abovedisplayskip}{9pt plus 2pt minus 2pt}
\setlength{\belowdisplayskip}{9pt plus 2pt minus 2pt}
\setlength{\abovedisplayshortskip}{4pt plus 1pt}
\setlength{\belowdisplayshortskip}{6pt plus 1pt minus 1pt}
On $\operatorname{Ran}P^\perp$ we have $\mathfrak H\ge1$ and $T\le2\mathfrak H$, so using \eqref{local:L0-lower} and $e\le v$ we obtain
\[
 M:=P^\perp(L_0-e)P^\perp\ge(\tfrac34-v)\mathfrak H-2v
 \ge(\tfrac34-3v)\mathfrak H\ge\tfrac14 T .
\]

Choosing the phase so that $\langle\Om_S,\Psi\rangle>0$, we write the normalized ground state vector as
\[
 \Psi=c_\Omega(\Om_S+\xi),
\]
where $c_\Omega:=\langle\Om_S,\Psi\rangle>0$ and $\xi:=c_\Omega^{-1}\Psi-\Om_S\in\operatorname{Ran}P^\perp$. Projecting the eigenvalue equation onto $\operatorname{Ran}P^\perp$ gives
\[
 0=c_\Omega^{-1}P^\perp(L_0-e)\Psi=P^\perp W\Om_S+M\xi ,
\]
since $(G-E)\Om_S=0$, $P^\perp\Om_S=0$ and $P^\perp\xi=\xi$. The bound $M\geq T/4$ on $\operatorname{Ran}P^\perp$ ensures that $M$ is invertible there. Inverting $M$ and using $\|\Psi\|=1$, we obtain
\begin{equation}\label{local:xi}
 \xi=-M^{-1}P^\perp W\Om_S,\qquad c_\Omega=(1+\|\xi\|^2)^{-1/2},\qquad
 \|T^{1/2}\xi\|\le4v ,
\end{equation}
where the second identity follows from the normalization of $\Psi$ and the orthogonality of $\Om_S$ and $\xi$, which give $1=c_\Omega^2(1+\|\xi\|^2)$. For the inequality in~\eqref{local:xi} we use the estimates
\begin{equation}\label{local:inverse-bounds}
 \|T^{1/2}M^{-1}T^{1/2}\|\le4\quad\text{on }\operatorname{Ran}P^\perp,
 \qquad \|T^{-1/2}P^\perp W\Om_S\|\le v ,
\end{equation}
which we explain as follows. Inverting the bound $M\geq T/4$ on $\operatorname{Ran}P^\perp$ gives $M^{-1}\leq4T^{-1}$ and hence the first estimate in~\eqref{local:inverse-bounds}. For the second in~\eqref{local:inverse-bounds} we use $[T,P^\perp]=0$, $T^{1/2}\Om_S=\Om_S$ and $\wt{W}{S}=v$.

If $\xi=0$ we set $U:=1$. Otherwise we set $u:=\xi/\|\xi\|$, $s_0:=c_\Omega\|\xi\|$, and, on the plane with ordered orthonormal basis $(\Om_S,u)$, define $U$ by the matrix
\begin{equation}\label{local:plane-rotation}
 \left[U\big|_{\operatorname{span}\{\Om_S,u\}}\right]_{(\Om_S,u)}
 :=\begin{pmatrix} c_\Omega & s_0 \\ -s_0 & c_\Omega \end{pmatrix}.
\end{equation}
We extend $U$ by the identity on the orthogonal complement of this plane. Then $U\Psi=\Om_S$ and
\[
 U-1=(c_\Omega-1)(P+|u\rangle\langle u|)+s_0(|\Om_S\rangle\langle u|-|u\rangle\langle\Om_S|).
\]
As $1-c_\Omega\le s_0\le\|\xi\|$ and $s_0\|T^{1/2}u\|\le4v$, the four rank-one terms give
\begin{equation}\label{local:rotation-bound}
 \|T^{1/2}(U^{\pm1}-1)\|\le16v .
\end{equation}

Next we prove the inequalities in~\eqref{local:two-bounds}, which we shall use to prove~\eqref{hook}. Recall that $T$ in the preceding estimates coincides by definition with $T_S$. Moreover, $Z$ is any interval of cells containing both $S$, on which $U$ acts, and $I$, which supports $\mathfrak L$. Since $T_S\ge1$, for either sign and every vector $\psi$ in the Fock space associated with $Z$, from~\eqref{local:rotation-bound} we have
\begin{equation}\label{local:two-bounds}
 \|T_S^{1/2}(U^{\pm1}-1)\psi\|^2\le(16v)^2\|T_S^{1/2}\psi\|^2,\qquad
 \|(U^{\pm1}-1)\psi\|^2\le(16v)^2\|\psi\|^2 .
\end{equation}
\newpage
We write $T_Z=T_S+\mathfrak H_{Z\setminus S}$, where $\mathfrak H_{Z\setminus S}:=\sum_{J'\in Z\setminus S}\mathfrak H_{J'}$. Since $U$ commutes with $\mathfrak H_{Z\setminus S}^{1/2}$, applying the second inequality in~\eqref{local:two-bounds} to $\mathfrak H_{Z\setminus S}^{1/2}\psi$ gives
\[
 \|\mathfrak H_{Z\setminus S}^{1/2}(U^{\pm1}-1)\psi\|^2
 =\|(U^{\pm1}-1)\mathfrak H_{Z\setminus S}^{1/2}\psi\|^2
 \le (16v)^2\|\mathfrak H_{Z\setminus S}^{1/2}\psi\|^2 .
\]
Adding this inequality to the first one in~\eqref{local:two-bounds} yields the bound
\[
 \|T_Z^{1/2}(U^{\pm1}-1)\psi\|^2
 \le (16v)^2\|T_Z^{1/2}\psi\|^2 ,
\]
which is equivalent to
\[
 \|T_Z^{1/2}(U^{\pm1}-1)T_Z^{-1/2}\|\le16v .
\]
For $U^{-1}=U^*$, taking the adjoint interchanges the two weights and preserves the norm. Thus
\begin{equation}\label{local:AZ-bound}
 A_Z:=T_Z^{-1/2}(U-1)T_Z^{1/2},\qquad
 \|A_Z\|=\|A_Z^*\|=\|T_Z^{1/2}(U^*-1)T_Z^{-1/2}\|\le16v .
\end{equation}

\emph{Proof of \eqref{hook}.} Expanding $U=1+(U-1)$ and $U^*=1+(U^*-1)$ gives
\begin{equation}\label{local:expansion}
 U\mathfrak L U^*-\mathfrak L=(U-1)\mathfrak L+\mathfrak L(U^*-1)+(U-1)\mathfrak L(U^*-1).
\end{equation}
We set $B_Z:=T_Z^{-1/2}\mathfrak L T_Z^{-1/2}$. From Subsection~\ref{sub:foldedbound} we derive $\|B_Z\|=\wt{\mathfrak L}{Z}\le\wt{\mathfrak L}{I}$ since $I\subseteq Z$. Multiplying \eqref{local:expansion} on the left and right by $T_Z^{-1/2}$ and substituting $\mathfrak L=T_Z^{1/2}B_ZT_Z^{1/2}$ gives
\begin{equation}\label{local:weighted-expansion}
 T_Z^{-1/2}(U\mathfrak L U^*-\mathfrak L)T_Z^{-1/2}=A_ZB_Z+B_ZA_Z^*+A_ZB_ZA_Z^* .
\end{equation}
Using~\eqref{local:AZ-bound}, we see that the two terms in~\eqref{local:weighted-expansion} that are linear in $A_Z$ and $A_Z^*$, respectively, contribute at most $16v\|B_Z\|$ each and the third at most $(16v)^2\|B_Z\|$. Thus
\[
 \wt{U\mathfrak L U^*-\mathfrak L}{Z}\le(32v+256v^2)\wt{\mathfrak L}{I}\le36v\,\wt{\mathfrak L}{I},
\]
which proves \eqref{hook} since $v\le1/64$ and $c_{\mathrm{LS}}=128$.

\emph{Estimate of $Y$ in~\eqref{local:Y}.} Since $U(E\one)U^*=E\one$, we have
\[
 Y=\bigl[U(G-E)U^*-(G-E)\bigr]+UWU^* .
\]
For the first term, $U(G-E)U^*-(G-E)$, we use the three terms in \eqref{local:expansion} with $\mathfrak L=G-E$ and $I=Z=S$. Since $0\le G-E\le\tfrac54\mathfrak H\le\tfrac54 T$, we obtain
\begin{equation}\label{local:bound-G}
 \wt{U(G-E)U^*-(G-E)}{S}
 \le(32v+256v^2)\wt{G-E}{S}\le(32v+256v^2)\,\tfrac54 .
\end{equation}
For the second term, $UWU^*$, we use $T=T_S$ and write
\begin{equation}\label{local:weighted-W}
 T^{-1/2}UWU^*T^{-1/2}=(1+A_S)(T^{-1/2}WT^{-1/2})(1+A_S^*) .
\end{equation}
The outer factors on the right-hand side of~\eqref{local:weighted-W} are adjoints of each other, with $\|T^{1/2}U^*T^{-1/2}\|=\|1+A_S^*\|\le1+16v$ since $\|A_S^*\|\le16v$. The middle factor has norm $\wt{W}{S}=v$. Hence
\begin{equation}\label{local:bound-W}
 \wt{UWU^*}{S}\le(1+16v)^2\wt{W}{S}=(1+16v)^2v .
\end{equation}
Adding the bounds in \eqref{local:bound-G} and \eqref{local:bound-W} and using $v\le1/64$ gives
\[
 \wt{Y}{S}\le (32v+256v^2)\,\tfrac54+(1+16v)^2v\le c_{\mathrm{LS}}v .
\]
Each of $U(G+W)U^*$ and $G$ has $\Om_S$ as an eigenvector, hence $[Y,P]=0$.
\end{proof}

\endgroup

\begingroup
\clearpage
% Keep the displays close to the corresponding steps in the induction.
\setlength{\abovedisplayskip}{6pt plus 2pt minus 2pt}
\setlength{\belowdisplayskip}{6pt plus 2pt minus 2pt}
\setlength{\abovedisplayshortskip}{2pt plus 1pt}
\setlength{\belowdisplayshortskip}{4pt plus 1pt minus 1pt}
\section{The uniform lattice gap by ordered block-diagonalization}\label{ind}
In this section we state and prove our main result, Theorem~\ref{indthm}. We apply the local conjugation of Lemma~\ref{one} first to single cells, then to pairs of adjacent cells, and so on. For each fixed number of cells we proceed from left to right, according to the ordering introduced in Definition~\ref{def:interval-order}. At each step we bound the updated potentials in the weighted norm to prove the local gap needed for the next conjugation. The last interval is the full chain, so the gap bound transfers by unitarity to the original Hamiltonian. As in the previous sections, we first treat \emph{aligned cells}. Remark~\ref{rounded} extends the proof to all admissible meshes and lengths.

\begin{theorem}[Uniform gap for general local potentials]\label{indthm}
Let $L>1$ and $\varepsilon$ be as in Definition~\ref{def:coordinates}, and choose $\boldsymbol{\sigma}\in\{0,1\}^2$ as in Definition~\ref{def:dirichlet}. For each $\mathcal C_J$, let $V^{\mathrm{bare}}_{J,\varepsilon}$ be a self-adjoint element of the even CAR algebra on the sites $i$ with $\dist(X_i,\mathcal C_J)\le 2$, satisfying \eqref{generalassumptions}. There exists $t_{\mathcal{V}}>0$, depending only on $\mathcal{V}$ (see~\eqref{generalassumptions}), such that for $0<|t|\le t_{\mathcal{V}}$ the Hamiltonian
\[
 H^\Lambda_{\varepsilon,\mathrm{bare}}(t)
 =H_{0,\Lambda,\varepsilon}
  +\operatorname{sgn}(t)\sqrt{|t|}
   \sum_{J=1}^{N^{\mathrm{cell}}}V^{\mathrm{bare}}_{J,\varepsilon}
\]
has a simple neutral ground state and
\[
 \gap H^\Lambda_{\varepsilon,\mathrm{bare}}(t)\ge\tfrac12
\]
uniformly in $\varepsilon$, $L$ and $\boldsymbol{\sigma}$.
\end{theorem}

Before proving Theorem~\ref{indthm}, we define the ordering of the local block-diagonalizations associated with the intervals $\mathcal S_{K,J}$ in \eqref{core}. We then give the algorithm for updating the effective potentials after each step. Finally, we introduce the constants and step-dependent functions used in the inductive proof, which begins on page~\pageref{proof:indthm}.

\begin{definition}[Indices, ordering and intersections]\label{def:interval-order}
Let
\[
 \mathcal L:=\{(K,J):1\le K\le N^{\mathrm{cell}},\ 1\le J\le N^{\mathrm{cell}}+1-K\}.
\]
We write $\alpha:=(K,J)$ for the label of the block-diagonalization step and $\beta:=(K',Q)$ for the label of the potential support. We order the pairs lexicographically, first by $K$ and then by $J$, from $(1,1)$ to $(N^{\mathrm{cell}},1)$. The predecessor $\alpha^-:=(K,J)_{-1}$ is
\begin{equation}\label{pred}
 \alpha^-:=
 \begin{cases}
 o,&(K,J)=(1,1),\\
 (K,J-1),&J>1,\\
 (K-1,N^{\mathrm{cell}}+2-K),&J=1,\ K>1 .
 \end{cases}
\end{equation}
We set $o\prec(1,1)$. The initial step $o$ after rotation by $D$ labels no interval. We write $\mathcal S_\alpha:=\mathcal S_{K,J}$. The inclusion $\mathcal S_\beta\subseteq\mathcal S_\alpha$ means that every cell index of $\mathcal S_\beta$ belongs to $\mathcal S_\alpha$, equivalently $J\le Q$ and $Q+K'-1\le J+K-1$. The inclusion is strict if at least one of these inequalities is strict. Two intervals intersect if they have at least one cell index in common. We define
\[
 \alpha\vee\beta:=(\max(J+K,Q+K')-\min(J,Q),\ \min(J,Q)).
\]
If $\mathcal S_\alpha\cap\mathcal S_\beta\ne\varnothing$, then
$\mathcal S_{\alpha\vee\beta}=\mathcal S_\alpha\cup\mathcal S_\beta$.
\end{definition}

By Lemma~\ref{lem:support}, the initial potential with label $\beta$ acts only on the Fock factors indexed by $\mathcal S_\beta$. If $\mathcal S_\alpha\cap\mathcal S_\beta=\varnothing$, every even operator supported on $\mathcal S_\alpha$ commutes with this potential.

\paragraph{The local Hamiltonian at the interval associated with the block-diagonalization step.}
We write $\Phi_\beta^-:=\Phi_\beta^{(\alpha^-)}$ for the effective potential with support label $\beta$ at the previous step. At the first step, $\Phi_\beta^-=\Phi_\beta^{(o)}$.

\newpage
On the Fock factors associated with $\mathcal S_\alpha$ we consider the local Hamiltonians $G_\alpha$ and $\widehat G_\alpha$ defined below. Whenever the hypotheses of Lemma~\ref{one} hold for $G=G_\alpha$ and $W=\Phi_\alpha^-$, we denote by $U_\alpha$ the unitary operator constructed in that lemma. We extend $U_\alpha$ by the identity on the remaining factors and set
\begin{align}
 G_\alpha&:=\mathfrak{H}_{\mathcal S_\alpha}+\sum_{\mathcal S_\beta\subsetneq \mathcal S_\alpha}\Phi_\beta^-,
 &E_\alpha&:=\langle\Om_{\mathcal S_\alpha},G_\alpha\Om_{\mathcal S_\alpha}\rangle,\label{Ga}\\
 \widehat G_\alpha&:=G_\alpha+\Phi_\alpha^-,
 &\delta_\alpha(Y)&:=U_\alpha YU_\alpha^*-Y .\label{Ta}
\end{align}
The first term in $G_\alpha$ is $\mathfrak H_{\mathcal S_\alpha}=\sum_{J'\in\mathcal S_\alpha}\mathfrak H_{J'}$. Here $\mathfrak H_{J'}=\dG(h_{J'}\oplus h_{J'})$ is the reference kinetic operator of the two fermion species associated with the cell $\mathcal C_{J'}$, defined in \eqref{Aj}. The second term sums the effective potentials $\Phi_\beta^-$ assigned to strict subintervals of $\mathcal S_\alpha$. Each such subinterval contains fewer cells, so its potential has already been block-diagonalized. The potential $\Phi_\alpha^-$ assigned to the whole interval enters $\widehat G_\alpha$ separately. For example, when $\alpha=(2,J)$,
\[
 G_{(2,J)}=\mathfrak H_J+\mathfrak H_{J+1}+\Phi_{1,J}^-+\Phi_{1,J+1}^-,
 \qquad
 \widehat G_{(2,J)}=G_{(2,J)}+\Phi_{2,J}^- .
\]

If $\mathcal S_\beta$ extends outside $\mathcal S_\alpha$, we exclude $\Phi_\beta^-$ from $G_\alpha$ even if the intervals overlap. The unitary operator $U_\alpha$ takes the ground state vector of $\widehat G_\alpha$ to $\Om_{\mathcal S_\alpha}$.

\paragraph{The full Hamiltonian and the block-diagonalization algorithm.}
We define
\begin{equation}\label{stageH}
 \boxed{\quad K_{\Lambda,\varepsilon}^{(K,J)}
 :=U_\alpha K_{\Lambda,\varepsilon}^{(\alpha^-)}U_\alpha^*
 =\sum_{J'=1}^{N^{\mathrm{cell}}} \mathfrak{H}_{J'}+
 \sum_{\beta\in\mathcal L}\Phi_\beta^{(K,J)} ,\quad}
\end{equation}
where $K_{\Lambda,\varepsilon}^{(o)}$ is defined in \eqref{initialH}.
For the chosen initial decomposition, the following two rules determine the effective potentials. At step $\alpha$ we replace the potential with support label $\alpha$ by
\begin{equation}\label{active}
 \mathrlap{\mathcal A)}\mathmakebox[.86\linewidth][c]{%
 \boxed{\quad\Phi_\alpha^{(\alpha)}:=U_\alpha \widehat G_\alpha U_\alpha^*-G_\alpha .\quad}}
\end{equation}
For each $\zeta\ne\alpha$ we set
\begin{equation}\label{update}
 \mathrlap{\mathcal B)}\mathmakebox[.86\linewidth][c]{%
 \boxed{\quad
 \Phi_\zeta^{(\alpha)}:=\Phi_\zeta^-+
 \sum_{\substack{\beta:\ \mathcal S_\beta\cap \mathcal S_\alpha\ne\varnothing,\ 
                    \mathcal S_\beta\not\subseteq \mathcal S_\alpha\\
                    \alpha\vee\beta=\zeta}}
       \delta_\alpha(\Phi_\beta^-) .
 \quad}}
\end{equation}
Both rules use only potentials from step $\alpha^-$, initially those from step $o$. We form $G_\alpha$ from the reference kinetic operators and the potentials on strict subintervals, add $\Phi_\alpha^-$ and construct $U_\alpha$ from $\widehat G_\alpha$. With this unitary operator, we apply rules $\mathcal A$ and $\mathcal B$. The resulting potentials are the inputs for the next step.

\emph{Explanation of rule $\mathcal A$.} At step $\alpha$ we apply Lemma~\ref{one} with $G=G_\alpha$ and $W=\Phi_\alpha^-$. The unitary operator $U_\alpha$ block-diagonalizes $\widehat G_\alpha$ with respect to $P_{\mathcal S_\alpha}$. Since $G_\alpha$ commutes with this projection, so does the updated potential $\Phi_\alpha^{(\alpha)}$ in \eqref{active}.

\emph{Explanation of rule $\mathcal B$.} Suppose $\mathcal S_\alpha\subsetneq\mathcal S_\zeta$. Then in the sum in \eqref{update} the choice $\beta=\zeta$ satisfies all three conditions. The interval $\mathcal S_\zeta$ intersects $\mathcal S_\alpha$, extends outside it, and satisfies $\alpha\vee\zeta=\zeta$. This label $\beta=\zeta$ occurs exactly once in the sum in \eqref{update}, for fixed $\alpha$ and $\zeta$. Combining its increment with the term preceding the sum gives
\[
 \Phi_\zeta^-+\delta_\alpha(\Phi_\zeta^-)
 =U_\alpha\Phi_\zeta^-U_\alpha^* .
\]
Figure~\ref{fig:increment} illustrates the case $\beta\ne\zeta$ in~\eqref{update}. The intervals $\mathcal S_\alpha$ and $\mathcal S_\beta$ share one cell. Rule $\mathcal B$ leaves $\Phi_\beta^-$ unchanged at its own label and assigns the increment $\delta_\alpha(\Phi_\beta^-)$ to their union $\mathcal S_\zeta$.

\begingroup
\setlength{\intextsep}{6pt}
\setlength{\abovecaptionskip}{5pt}
\begin{figure}[H]\centering
% The same drawing is embedded below for compilation from the TeX file alone.
\IfFileExists{Insulator-Figure-5.pdf}{%
\includegraphics[trim=6pt 6pt 6pt 6pt,clip]{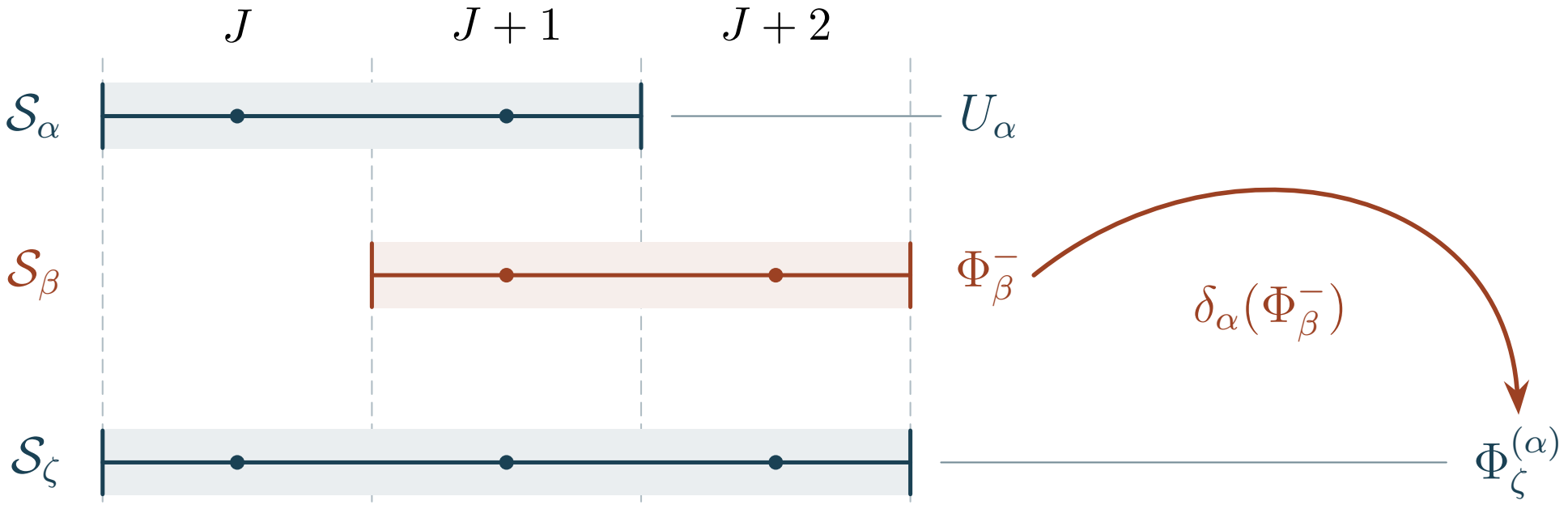}%
}{%
\begin{tikzpicture}[x=1cm,y=1cm,line cap=round,line join=round,
   index/.style={anchor=east,inner sep=0pt,font=\large},
   op/.style={inner sep=1.5pt,font=\large},
   bound/.style={line width=.95pt}]
% The cells are aligned vertically. The middle column is the common cell.
\foreach \x/\lab in {1.1/J,3.3/{J+1},5.5/{J+2}}{
  \node at (\x,3.57) {$\lab$};
}
\foreach \x in {0,2.2,4.4,6.6}
  \draw[ink!34,densely dashed,thin] (\x,3.30)--(\x,-.33);
% The three assigned sets of cells.
\foreach \x/\xx/\y/\lab/\clr in {0/4.4/2.83/\alpha/ink,2.2/6.6/1.53/\beta/rust,0/6.6/0/\zeta/ink}{
 \node[index,text=\clr] at (-.32,\y) {$\mathcal S_{\lab}$};
 \fill[\clr!9] (\x,\y-.27) rectangle (\xx,\y+.27);
 \draw[bound,\clr] (\x,\y) -- (\xx,\y);
 \foreach \z in {\x,\xx}
    \draw[bound,\clr] (\z,\y-.26)--(\z,\y+.26);
}
\foreach \x/\y/\clr in {1.1/2.83/ink,3.3/2.83/ink,3.3/1.53/rust,5.5/1.53/rust,1.1/0/ink,3.3/0/ink,5.5/0/ink}
  \fill[\clr] (\x,\y) circle (1.7pt);
% The old potential and the new potential have distinct interval labels.
\draw[ink!60,thin] (4.65,2.83)--(6.85,2.83);
\node[op,text=ink] at (7.24,2.83) {$U_\alpha$};
\node[op,text=rust] (old) at (7.24,1.53) {$\Phi_\beta^-$};
\node[op,text=ink] (new) at (11.57,0) {$\Phi_\zeta^{(\alpha)}$};
\draw[ink!60,thin] (6.85,0)--(10.98,0);
% Only the increment is added to the potential with label zeta.
\draw[rust,line width=1.05pt,-{Stealth[length=2.8mm,width=2.05mm]}]
  ([xshift=1pt]old.east) .. controls (9.13,2.76) and (11.45,2.32) .. ([yshift=1pt]new.north);
\node[op,text=rust] at (9.54,1.24) {$\delta_\alpha(\Phi_\beta^-)$};
\end{tikzpicture}%
}
\caption{The contribution of $\beta\ne\zeta$ in rule $\mathcal B$ for $\alpha=(2,J)$, $\beta=(2,J+1)$ and $\zeta=\alpha\vee\beta=(3,J)$. Each dot represents one cell. The arrow shows the increment $\delta_\alpha(\Phi_\beta^-)$ added to $\Phi_\zeta^{(\alpha)}$. The original term $\Phi_\beta^-$ is renamed $\Phi_\beta^{(\alpha)}$.}\label{fig:increment}
\end{figure}
\endgroup

Notice that, according to rules $\mathcal A$ and $\mathcal B$, if $\beta\ne\alpha$ and either $\mathcal S_\beta\subsetneq\mathcal S_\alpha$ or $\mathcal S_\beta\cap\mathcal S_\alpha=\varnothing$, then
\[
 \Phi_\beta^{(\alpha)}:=\Phi_\beta^- .
\]
Indeed, in the first case $\Phi_\beta^-$ enters $\widehat G_\alpha$, so rule $\mathcal A$ assigns the increment $\delta_\alpha(\Phi_\beta^-)$ to $\Phi_\alpha^{(\alpha)}$. In the second case $\Phi_\beta^-$ commutes with $U_\alpha$, so this increment vanishes. In both cases the sum in~\eqref{update} for $\zeta=\beta$ is empty since $\mathcal S_\alpha\not\subseteq\mathcal S_\beta$.

\begin{remark*}
The support label $\beta$ specifies a set $\mathcal S_\beta$ on which $Y:=\Phi_\beta^-$ is supported. We point out that this set may include cells on which $Y$ acts as the identity.\footnote{For example, when $\alpha=(2,J)$ and $\beta=(2,J+1)$, the two sets share cell $J+1$, while cell $J+2$ lies outside $\mathcal S_\alpha$. In this case $\Phi_\beta^{(\alpha)}=\Phi_\beta^-$, and rule $\mathcal B$ assigns the increment $\delta_\alpha(Y)$ to the three-cell union $\mathcal S_{\alpha\vee\beta}=\{J,J+1,J+2\}$. This assignment applies even if $Y$ acts as the identity on cell $J+2$. In that case $\delta_\alpha(Y)$ also acts as the identity on that factor, since $U_\alpha$ acts only on cells $J$ and $J+1$.}
\end{remark*}

\emph{Verification.}\phantomsection\label{verification:rules} The algorithm is formally (i.e., provided the unitary operators $U_\alpha$ are well defined) consistent with the iterative definition of $K_{\Lambda,\varepsilon}^{(K,J)}$ in \eqref{stageH}. To verify this, we split $K_{\Lambda,\varepsilon}^{(\alpha^-)}$ into three groups of terms:
\begin{itemize}[nosep,topsep=3pt,itemsep=1pt]
 \item $\widehat G_\alpha$,
 \item the reference kinetic operators $\mathfrak H_{J'}$ with $J'\notin\mathcal S_\alpha$,
 \item the effective potentials $\Phi_\beta^-$ with $\mathcal S_\beta\not\subseteq\mathcal S_\alpha$.
\end{itemize}
Under conjugation by $U_\alpha$ we have the following.
\begin{itemize}[nosep,topsep=3pt,itemsep=1pt]
 \item The first group becomes $G_\alpha+\Phi_\alpha^{(\alpha)}$ by rule $\mathcal A$.
 \item The even unitary operator $U_\alpha$ commutes with the exterior reference kinetic operators and all potentials on intervals disjoint from $\mathcal S_\alpha$.
 \item Each remaining $\Phi_\beta^-$ in the third group contributes itself plus $\delta_\alpha(\Phi_\beta^-)$ by rule $\mathcal B$. This increment $\delta_\alpha(\Phi_\beta^-)$ acts only on $\mathcal S_\alpha\cup\mathcal S_\beta$.
 \item The potentials on strict subintervals keep their values in $G_\alpha$, since \eqref{active} accounts for the conjugation of the entire local Hamiltonian.
\end{itemize}
This proves \eqref{stageH}. Each potential with support label $\zeta$ acts only on the Fock factors associated with $\mathcal S_\zeta$. Once the potential assigned to an interval has been block-diagonalized at the corresponding step, its value at that label is frozen. A later conjugation can change only potentials assigned to the interval of that step or to a larger union in \eqref{update}.

On $S=\mathcal S_\alpha$ the local charge is $\mathcal Q_S:=\sum_{i\in(\mathcal C_{K,J})_\varepsilon}(b_i^*b_i-a_i^*a_i)$. Since $[\widehat G_\alpha,\mathcal Q_S]=0$, its simple ground state vector $\Psi_\alpha$ has definite charge. Its nonzero vacuum overlap forces that charge to vanish. As in Lemma~\ref{one}, we write $\Psi_\alpha=c_\alpha(\Om_{\mathcal S_\alpha}+\xi_\alpha)$. If $\xi_\alpha\ne0$, the rotation on the plane spanned by $\Om_{\mathcal S_\alpha}$ and $\xi_\alpha/\|\xi_\alpha\|$ commutes with charge, since both vectors are neutral and $U_\alpha$ acts as the identity on the orthogonal complement. If $\xi_\alpha=0$, then $U_\alpha=\one$. In both cases $U_\alpha$ is even, since $(-1)^N=(-1)^{\mathcal Q}$.

\setlength{\abovedisplayskip}{4pt plus 1pt minus 1.5pt}
\setlength{\belowdisplayskip}{4pt plus 1pt minus 1.5pt}
\setlength{\abovedisplayshortskip}{1pt plus 1pt}
\setlength{\belowdisplayshortskip}{3pt plus 1pt minus 1pt}
\paragraph{Quantities in the inductive statement.}
For $\beta=(K',Q)$ let $r(\beta):=K'-1$ count the edges in $\mathcal S_\beta$. Here $a,b,c$ are scalar constants. We set $c:=c_{\mathrm{LS}}=128$ and define
\begin{equation}\label{parameters}
 \begin{aligned}
 a&:=1/(1024c^2),& b&:=1/4,& f_r&:=a b^r/(r+1)^2,\\
 d_r&:=2ca\,2^{-r},& D_*&:=\sum_{r\ge0}d_r=4ca,&
 \delta_*&:=f_2/2=a/288 .
 \end{aligned}
\end{equation}
After step $\tau$ define the weight $p_\tau(S)$ by
\begin{equation}\label{ind:weight}
 p_\tau(S):=\prod_{\substack{\chi\in\mathcal L,\ \chi\preceq \tau\\ \mathcal S_\chi\subseteq S}}
 (1+d_{r(\chi)}),\qquad p_o(S):=1.
\end{equation}
Each factor in~\eqref{ind:weight} accounts for a conjugation on a subinterval of $S$ whose potential has been block-diagonalized by step $\tau$. An interval with $r$ edges contains at most $r+1$ subintervals with any given number of cells, hence $p_\tau(S)\le e^{D_*(r+1)}$.

\begin{proof}[Proof of Theorem~\ref{indthm}]\phantomsection\label{proof:indthm}
\emph{Inductive statement.}
At the initial step $\tau=o$ and after every block-diagonalization step $\tau$, we prove the following assertions.
\begin{enumerate}[topsep=4pt,itemsep=3pt,parsep=0pt]
\item\label{ind:properties} The exact decomposition \eqref{stageH} holds (at $o$ use \eqref{initialH}). Each $\Phi_\zeta^{(\tau)}$ is self-adjoint, even and charge-preserving, and acts only on the Fock factors associated with $\mathcal S_\zeta$. Once block-diagonalized at step $\zeta$, it commutes with $P_{\mathcal S_\zeta}$ and remains unchanged at all later steps.
\item\label{ind:weighted-bounds} With $r:=r(\zeta)$, the bound is
\begin{equation}\label{budget}
 \wt{\Phi_\zeta^{(\tau)}}{\mathcal S_\zeta}\le
 \begin{cases}f_r p_\tau(\mathcal S_\zeta),&\zeta\succ \tau,\\
 c f_r p_\tau(\mathcal S_\zeta),&\zeta\preceq \tau .
 \end{cases}
\end{equation}
\item\label{ind:local} If $\alpha$ labels the next step, $G_\alpha$ has the vacuum as its simple ground state and satisfies the two form bounds of Lemma~\ref{one},
\[
 \tfrac34\,\mathfrak{H}_{\mathcal S_\alpha}\le G_\alpha-E_\alpha
 \le\tfrac54\,\mathfrak{H}_{\mathcal S_\alpha} .
\]
The perturbed local Hamiltonian $\widehat G_\alpha$ has a simple neutral ground state with nonzero vacuum overlap and a spectral gap above its ground state energy of at least $1/2$. Consequently the next unitary conjugation is well defined with the bounds of Lemma~\ref{one}.
\end{enumerate}

\begingroup
\setlength{\abovedisplayskip}{4pt plus 1pt minus 1pt}
\setlength{\belowdisplayskip}{4pt plus 1pt minus 1pt}
\setlength{\jot}{2pt}
\emph{Basis, $\tau=o$.}
We assign the initial potentials according to \eqref{geninit}. Equation~\eqref{initialH} and Lemma~\ref{lem:support} give point~\ref{ind:properties}. To prove point~\ref{ind:weighted-bounds}, we choose the coupling constant $t$ so that
\[
 \wt{\Phi_\zeta^{(o)}}{\mathcal S_\zeta}\le f_{r(\zeta)}/2
 \qquad(\zeta\in\mathcal L).
\]
By Lemma~\ref{lem:support}, $r(\zeta)\le2$ for every nonzero initial potential. Since $f_r$ decreases, it suffices to bound the right-hand side of \eqref{small} by $\delta_*=f_2/2$. For $\sqrt{t}=\ell^{-1}\le1/32$, we have $8\pi^2t\le8\pi\sqrt{t}$. Using $m\varepsilon\ge\ell/16$ at each cut, we obtain
\[
 \wt{\Phi_\zeta^{(o)}}{\mathcal S_\zeta}
 \le\gamma_{m\varepsilon}+3\mathcal{V}\sqrt{t}
 \le (2\sqrt2\,\pi+3\mathcal{V})\sqrt{t}+8\pi^2t
 \le (2\sqrt2\,\pi+3\mathcal{V})\sqrt{t}+8\pi\sqrt{t} .
\]
We choose $t_{\mathcal{V}}>0$ so that
\[
 \sqrt{t_{\mathcal{V}}}\le1/32,\qquad
 (2\sqrt2\,\pi+3\mathcal{V})\sqrt{t_{\mathcal{V}}}+8\pi^2t_{\mathcal{V}}\le\delta_* .
\]
This choice depends only on $\mathcal{V}$ (see~\eqref{generalassumptions}). For $0<t\le t_{\mathcal{V}}$ we obtain \eqref{budget} at $\tau=o$ since $p_o(S)=1$ by definition.

For $\alpha=(1,1)$ we have $G_\alpha=\mathfrak H_1$ and $E_\alpha=0$. Both form bounds are immediate, and $\mathfrak H_1\ge N_1$ gives simplicity of the vacuum ground state. Since $\wt{\Phi_{1,1}^{(o)}}{\{1\}}\le a/2\le 1/64$, Lemma~\ref{one} gives point~\ref{ind:local}. If $\Phi_{1,1}^{(o)}=0$, the local Hamiltonian $\widehat G_{(1,1)}$ coincides with $\mathfrak H_1$ and already has the vacuum as its ground state vector. In this case we set $U_{(1,1)}:=\one$.

\emph{Inductive hypothesis.} Fix $\alpha=(K,J)$ and assume the statements through $\tau=\alpha^-$. When summing the earlier changes of a given potential, we use inductively the bounds already established through step $\alpha^-$.

\newpage
\setlength{\baselineskip}{12.9pt}
\emph{Verification of point~\ref{ind:local} from points~\ref{ind:properties} and~\ref{ind:weighted-bounds}.} For a block-diagonalized potential on an interval with $k'$ internal edges, \eqref{budget} gives
\[
 \wt{\Phi_\zeta^-}{\mathcal S_\zeta}\le 2ca\,2^{-k'}
 \qquad\text{since } e^{D_*}\le 2 \text{ and } be^{D_*}\le 1/2 .
\]
The potential on each strict subinterval of $\mathcal S_\alpha$ has already been block-diagonalized and commutes with the local vacuum projection by point~\ref{ind:properties}. We apply both inequalities of Lemma~\ref{center} to each such $\Phi_\zeta^-$, subtracting its local vacuum expectation. These expectations sum to $E_\alpha$ by the definition of $E_\alpha$ in \eqref{Ga}, since the reference kinetic operators annihilate the vacuum. Each cell belongs to at most $k'+1$ intervals with $k'$ edges. Thus
\begin{equation}\label{relG}
 (1-\theta)\mathfrak{H}_{\mathcal S_\alpha}\le G_\alpha-E_\alpha\le
 (1+\theta)\mathfrak{H}_{\mathcal S_\alpha},\qquad
 \theta:=6ca\sum_{k'\ge0}(k'+1)2^{-k'}=24ca\le1/4 .
\end{equation}
As $\theta\le1/4$, \eqref{relG} gives both inequalities in point~\ref{ind:local}. Together with $\mathfrak H_{\mathcal S_\alpha}\ge 1-P_{\mathcal S_\alpha}$, the lower bound gives a gap of at least $3/4$ above the vacuum energy $E_\alpha$. The upper bound gives $\wt{G_\alpha-E_\alpha}{\mathcal S_\alpha}\le5/4$, as required to estimate the change of $G_\alpha-E_\alpha$ under conjugation in \eqref{local:bound-G}. For the effective potential $\Phi_\alpha^-$ to be block-diagonalized, \eqref{budget} gives $v:=\wt{\Phi_\alpha^-}{\mathcal S_\alpha}\leq 2a\,2^{-r(\alpha)}\leq 1/64$, as detailed below.
We can therefore apply Lemma~\ref{one}. Here $e_\alpha:=E_0(\widehat G_\alpha)$ denotes the ground state energy of $\widehat G_\alpha$. Since in the proof of Lemma~\ref{one} we subtract $E_\alpha$ from $\widehat G_\alpha$, the ground state energy $e$ of the shifted Hamiltonian $L_0:=\widehat G_\alpha-E_\alpha\one$ satisfies $e=e_\alpha-E_\alpha$. Thus $L_0-e\one=\widehat G_\alpha-e_\alpha\one$, and the estimate on $M$ in that proof gives
\[
 (1-P_{\mathcal S_\alpha})(\widehat G_\alpha-e_\alpha\one)(1-P_{\mathcal S_\alpha})
 \ge\tfrac14 T_{\mathcal S_\alpha}
 \quad\text{on }\operatorname{Ran}(1-P_{\mathcal S_\alpha}).
\]
We denote the restriction of the operator on the left to this subspace by $M_\alpha$. Its inverse satisfies
\[
 \big\|T_{\mathcal S_\alpha}^{1/2}M_\alpha^{-1}T_{\mathcal S_\alpha}^{1/2}\big\|\le4 .
\]
Projecting the eigenvalue equation for $\Psi_\alpha$ onto the same subspace gives
\[
 \xi_\alpha=-M_\alpha^{-1}(1-P_{\mathcal S_\alpha})\Phi_\alpha^-\Om_{\mathcal S_\alpha},
 \qquad \|T_{\mathcal S_\alpha}^{1/2}\xi_\alpha\|\le4v .
\]
By the proof of Lemma~\ref{one}, the rotation \eqref{local:plane-rotation} thus satisfies $\|T_{\mathcal S_\alpha}^{1/2}(U_\alpha^{\pm1}-\one)\|\le16v$. For $\mathcal S_\beta$ meeting $\mathcal S_\alpha$, set $Z:=\mathcal S_\alpha\cup\mathcal S_\beta$. By \eqref{hook}, the change of $\Phi_\beta^-$ under conjugation by $U_\alpha$ satisfies
\begin{equation}\label{overlap:increment}
 \wt{U_\alpha\Phi_\beta^-U_\alpha^*-\Phi_\beta^-}{Z}
 \le c v\,\wt{\Phi_\beta^-}{\mathcal S_\beta}
 \le d_{r(\alpha)}\,\wt{\Phi_\beta^-}{\mathcal S_\beta},
\end{equation}
where, since $\alpha\succ\alpha^-$, we have applied the first inequality in \eqref{budget} with $\zeta=\alpha$ and $\tau=\alpha^-$. Setting $r:=r(\alpha)$, we obtain
\[
 v\leq f_r\,p_{\alpha^-}(\mathcal S_\alpha)
 \leq \frac{ab^r}{(r+1)^2}e^{D_*(r+1)}
 =\frac{ae^{D_*}(be^{D_*})^r}{(r+1)^2}
 \leq 2a\,2^{-r},
\]
where in the last inequality we have used
\[
 e^{D_*}\leq 2,\qquad be^{D_*}\leq \frac12,
\]
since $b:=1/4$ and $D_*:=4ca$. Thus $cv\leq 2ca\,2^{-r}=d_{r(\alpha)}$ by \eqref{parameters}.

\emph{Inductive step, $\tau=\alpha$.} Apply rules $\mathcal A$ and $\mathcal B$ in \eqref{active} and \eqref{update}. The verification on page~\pageref{verification:rules} proves the exact decomposition \eqref{stageH} and the localization properties of the effective potentials. Self-adjointness, evenness and charge conservation follow from the inductive hypothesis, the properties of $U_\alpha$ and rules $\mathcal A$ and $\mathcal B$. By Lemma~\ref{one}, the potential $\Phi_\alpha^{(\alpha)}$ commutes with $P_{\mathcal S_\alpha}$, while all previously block-diagonalized potentials remain unchanged by rule $\mathcal B$ and the ordering of the intervals. This proves all the assertions in point~\ref{ind:properties}.\par
\endgroup

We now verify point~\ref{ind:weighted-bounds} of the inductive statement for the different groups of effective potentials at step $\tau=\alpha$. We write $\tau^-:=\alpha^-$. If $\mathcal S_\alpha\not\subseteq\mathcal S_\zeta$, the sum in \eqref{update} is empty and $p_\tau(\mathcal S_\zeta)=p_{\tau^-}(\mathcal S_\zeta)$. In this case \eqref{budget} follows directly from the inductive hypothesis.

\smallskip
\noindent\textbf{A)} \emph{The potential $\Phi_\alpha^{(\alpha)}$.}
With $r:=r(\alpha)$, Lemma~\ref{one} applied to \eqref{active} and the inductive hypothesis \eqref{budget} at step $\tau^-$ give
\[
 \wt{\Phi_\alpha^{(\alpha)}}{\mathcal S_\alpha}
 \leq c\,\wt{\Phi_\alpha^-}{\mathcal S_\alpha}
 \leq c f_r\,p_{\tau^-}(\mathcal S_\alpha)
 \leq c f_r\,p_\tau(\mathcal S_\alpha).
\]
Here $\alpha\succ \tau^-$, so we use the first bound in \eqref{budget}. The last inequality follows because $p_\tau(\mathcal S_\alpha)$ is nondecreasing in $\tau$.

\smallskip
\noindent\textbf{B)} \emph{The potentials $\Phi_\zeta^{(\alpha)}$ with $\zeta\ne\alpha$ and $\mathcal S_\alpha\subsetneq\mathcal S_\zeta$.}
We separate the summand with $\beta=\zeta$ in \eqref{update} and combine it with $\Phi_\zeta^-$. This gives
\[
 \Phi_\zeta^{(\alpha)}
 = U_\alpha\Phi_\zeta^-U_\alpha^*
 +\sum_{\substack{\beta\ne\zeta,\ \alpha\vee\beta=\zeta\\
       \mathcal S_\beta\cap\mathcal S_\alpha\ne\varnothing,\ 
       \mathcal S_\beta\not\subseteq\mathcal S_\alpha}}
   \delta_\alpha(\Phi_\beta^-).
\]

\smallskip
\noindent\textbf{B1)} \emph{The contribution $U_\alpha\Phi_\zeta^-U_\alpha^*$.}
By the triangle inequality and \eqref{overlap:increment} with $\beta=\zeta$ and $Z=\mathcal S_\zeta$, we obtain
\[
 \begin{aligned}
 \wt{U_\alpha\Phi_\zeta^-U_\alpha^*}{\mathcal S_\zeta}
 &\leq \wt{\Phi_\zeta^-}{\mathcal S_\zeta}
       +\wt{\delta_\alpha(\Phi_\zeta^-)}{\mathcal S_\zeta}\\
 &\leq (1+d_{r(\alpha)})\,\wt{\Phi_\zeta^-}{\mathcal S_\zeta}.
 \end{aligned}
\]
Since $\mathcal S_\alpha\subsetneq\mathcal S_\zeta$, the definition of $p_\tau$ gives
\[
 p_\tau(\mathcal S_\zeta)=(1+d_{r(\alpha)})\,p_{\tau^-}(\mathcal S_\zeta).
\]
Thus, after division by $p_\tau(\mathcal S_\zeta)$, this contribution is bounded by the previous weighted norm divided by $p_{\tau^-}(\mathcal S_\zeta)$.

\smallskip
\noindent\textbf{B2)} \emph{The remaining contributions} correspond to the summands with $\beta\ne\zeta$ in the sum in \eqref{update}. The inductive hypothesis \eqref{budget} bounds $\wt{\Phi_\beta^-}{\mathcal S_\beta}$, whereas we need to estimate $\wt{\delta_\alpha(\Phi_\beta^-)}{\mathcal S_\zeta}$. For each of these summands,
\[
 Z:=\mathcal S_\alpha\cup\mathcal S_\beta=\mathcal S_\zeta.
\]
We apply \eqref{hook} of Lemma~\ref{one} with $S=\mathcal S_\alpha$, $I=\mathcal S_\beta$ and $\mathfrak L=\Phi_\beta^-$. Since $v=\wt{\Phi_\alpha^-}{\mathcal S_\alpha}$, the first inequality in \eqref{overlap:increment} reads
\begin{equation}\label{growth:pair}
 \boxed{\quad
 \wt{\delta_\alpha(\Phi_\beta^-)}{\mathcal S_\zeta}
 \leq c\,\wt{\Phi_\alpha^-}{\mathcal S_\alpha}
          \wt{\Phi_\beta^-}{\mathcal S_\beta}.
 \quad}
\end{equation}
The three weighted norms refer to three different intervals. The two norms on the right are precisely those controlled by the inductive hypothesis at step $\tau^-$. The norm on the left is taken on the union, as required by the support label $\zeta$.

As explained after \eqref{even-tensor-support}, extending $\Phi_\beta^-$ by the identity to the larger interval $\mathcal S_\zeta$ cannot increase its weighted norm. Indeed,
\[
 T_{\mathcal S_\zeta}
 =T_{\mathcal S_\beta}+\mathfrak H_{\mathcal S_\zeta\setminus\mathcal S_\beta}
 \geq T_{\mathcal S_\beta}.
\]
Thus the two form bounds $-qT_{\mathcal S_\beta}\leq\Phi_\beta^-\leq qT_{\mathcal S_\beta}$, with $q:=\wt{\Phi_\beta^-}{\mathcal S_\beta}$, also hold with $T_{\mathcal S_\zeta}$ in place of $T_{\mathcal S_\beta}$. By \eqref{norm},
\[
 \wt{\Phi_\beta^-}{\mathcal S_\zeta}\leq\wt{\Phi_\beta^-}{\mathcal S_\beta}.
\]
Lemma~\ref{one} further controls the change under conjugation by $U_\alpha$ through the factor $c\,\wt{\Phi_\alpha^-}{\mathcal S_\alpha}$ in \eqref{growth:pair}.

Combining \textbf{B1)} and \textbf{B2)} by the triangle inequality gives
\begin{equation}\label{growth:step}
 \frac{\wt{\Phi_\zeta^{(\alpha)}}{\mathcal S_\zeta}}{p_\tau(\mathcal S_\zeta)}
 \leq
 \frac{\wt{\Phi_\zeta^-}{\mathcal S_\zeta}}{p_{\tau^-}(\mathcal S_\zeta)}
 +\sum_{\beta}^{\prime}
 \frac{\wt{\delta_\alpha(\Phi_\beta^-)}{\mathcal S_\zeta}}{p_\tau(\mathcal S_\zeta)},
\end{equation}
where the prime restricts the sum to the indices in \textbf{B2)}.

\emph{Iteration of the inequality in \eqref{growth:step}.}
Fix $\zeta\succ\alpha$ and set $S:=\mathcal S_\zeta$, $r:=r(\zeta)$. We follow the potential with support label $\zeta$ from the initial step $o$ through step $\alpha$. Throughout this iteration the interval $S$ in the weighted norm remains fixed. For brevity we write
\[
 A_\tau:=\frac{\wt{\Phi_\zeta^{(\tau)}}{S}}{p_\tau(S)},\qquad
 R_\gamma:=\sum_\beta^\prime
 \frac{\wt{\delta_\gamma(\Phi_\beta^{(\gamma^-)})}{S}}{p_\gamma(S)} .
\]
Here $A_\tau$ is the weighted norm at step $\tau$ divided by $p_\tau(S)$. In $R_\gamma$ we sum the weighted norms of the increments in \textbf{B2)} at step $\gamma$ and divide by $p_\gamma(S)$.

Consider any $\gamma\in\mathcal L$ with $\gamma\preceq\alpha$. If $\mathcal S_\gamma\subseteq S$, then the inclusion is strict, since $\gamma\prec\zeta$. Before division by $p_\gamma(S)$, \textbf{B1)} and \textbf{B2)} give
\[
 \wt{\Phi_\zeta^{(\gamma)}}{S}
 \leq (1+d_{r(\gamma)})\,\wt{\Phi_\zeta^{(\gamma^-)}}{S}
       +p_\gamma(S)R_\gamma .
\]
\begingroup
\setlength{\abovedisplayskip}{3pt plus 1pt minus 1.5pt}
\setlength{\belowdisplayskip}{3pt plus 1pt minus 1.5pt}
\setlength{\belowdisplayshortskip}{2pt plus 1pt minus 1pt}
The purpose of the weight is to absorb the factor $1+d_{r(\gamma)}$. Indeed, the definition of $p_\gamma(S)$ gives
\[
 \frac{1+d_{r(\gamma)}}{p_\gamma(S)}=\frac{1}{p_{\gamma^-}(S)} .
\]
Dividing the estimate for the potential by $p_\gamma(S)$ therefore gives
\[
 A_\gamma
 \leq \frac{1+d_{r(\gamma)}}{p_\gamma(S)}
       \wt{\Phi_\zeta^{(\gamma^-)}}{S}+R_\gamma
 = A_{\gamma^-}+R_\gamma .
\]
If $\mathcal S_\gamma\not\subseteq S$, every union in \eqref{update} contains a cell outside $S$. Thus $\Phi_\zeta^{(\gamma)}=\Phi_\zeta^{(\gamma^-)}$, $p_\gamma(S)=p_{\gamma^-}(S)$ and $R_\gamma=0$. The same inequality holds with the equality sign in this case.

Let $n_\alpha$ count the steps through $\alpha$. We list them as $\tau_1=(1,1),\ldots,\tau_{n_\alpha}=\alpha$ in the order of Definition~\ref{def:interval-order}. For $1\leq u\leq n_\alpha$ and with $\tau_0:=o$, we have $\tau_u^-=\tau_{u-1}$, so we can write the inequalities
\begin{equation}\label{growth:difference}
 A_{\tau_u}-A_{\tau_{u-1}}\leq R_{\tau_u},
 \qquad 1\leq u\leq n_\alpha .
\end{equation}
By adding the inequalities in \eqref{growth:difference}, each intermediate $A_{\tau_u}$, $1\leq u<n_\alpha$, occurs with a plus sign at step $\tau_u$ and a minus sign at step $\tau_{u+1}$. The sum therefore telescopes as follows
\[
 A_\alpha-A_o
 =\sum_{u=1}^{n_\alpha}\bigl(A_{\tau_u}-A_{\tau_{u-1}}\bigr)
 \leq\sum_{u=1}^{n_\alpha}R_{\tau_u}.
\]
Since $p_o(S)=1$, we obtain
\begin{equation}\label{growth:iteration}
 \boxed{\quad
 \frac{\wt{\Phi_\zeta^{(\alpha)}}{S}}{p_\alpha(S)}
 \leq \wt{\Phi_\zeta^{(o)}}{S}
 +\sum_{\substack{\gamma\in\mathcal L\\ \gamma\preceq\alpha}}
  \sum_{\beta}^{\prime}
  \frac{\wt{\delta_\gamma(\Phi_\beta^{(\gamma^-)})}{S}}{p_\gamma(S)} .
 \quad}
\end{equation}
At each step $\gamma$, the prime refers to \textbf{B2)} with $\gamma$ in place of $\alpha$. Since $\wt{\Phi_\zeta^{(o)}}{S}\le f_r/2$, it suffices to bound the double sum by $f_r/2$.

It remains to count the number of increments from hooked potentials involved in the growth process. For each pair $(\gamma,\beta)$ in the double sum in \eqref{growth:iteration}, the potential $\Phi_\beta^{(\gamma^-)}$ is hooked at step $\gamma$ in the following sense: the intervals $\mathcal S_\gamma$ and $\mathcal S_\beta$ intersect, neither contains the other, and $\mathcal S_\gamma\cup \mathcal S_\beta=S$. If $\mathcal S_\gamma$ and $\mathcal S_\beta$ have $k$ and $k'$ edges, respectively, with $k,k'<r$, then $\mathcal S_\gamma\cap \mathcal S_\beta$ has $h:=k+k'-r\ge0$ edges. For fixed $(k,k')$ there are at most two ordered pairs, according to which interval starts at the left endpoint of $S$. Each step occurs once. A one-cell interval cannot cross another, but we may include zero lengths in the bound.

By using the estimate in \eqref{growth:pair} at step $\gamma$, we bound the summand in \eqref{growth:iteration} as follows
\[
 \frac{\wt{\delta_\gamma(\Phi_\beta^{(\gamma^-)})}{S}}{p_\gamma(S)}
 \leq
 \frac{c\,\wt{\Phi_\gamma^{(\gamma^-)}}{\mathcal S_\gamma}
          \wt{\Phi_\beta^{(\gamma^-)}}{\mathcal S_\beta}}
      {p_{\gamma^-}(\mathcal S_\gamma)\,p_{\gamma^-}(\mathcal S_\beta)}
 \,\cdot\,\frac{p_{\gamma^-}(\mathcal S_\gamma)\,p_{\gamma^-}(\mathcal S_\beta)}{p_\gamma(S)} .
\]
By the definition of the weights in~\eqref{ind:weight},
\[
 \frac{p_{\gamma^-}(\mathcal S_\gamma)\,p_{\gamma^-}(\mathcal S_\beta)}{p_\gamma(S)}
 \leq p_{\gamma^-}(\mathcal S_\gamma\cap \mathcal S_\beta)\leq e^{D_*(h+1)} .
\]
Since $S=\mathcal S_\gamma\cup \mathcal S_\beta$, the denominator cancels one factor $1+d_{r(\chi)}$ per label $\chi$ in the numerator. A second copy occurs precisely when $\chi\prec\gamma$ and $\mathcal S_\chi\subseteq \mathcal S_\gamma\cap \mathcal S_\beta$. These copies give $p_{\gamma^-}(\mathcal S_\gamma\cap \mathcal S_\beta)$, and each remaining denominator factor is at least one. The bound after~\eqref{ind:weight} applies to the $h+1$ cells of $\mathcal S_\gamma\cap \mathcal S_\beta$. Hence
\begin{equation}\label{growth:normalized}
 \frac{\wt{\delta_\gamma(\Phi_\beta^{(\gamma^-)})}{S}}{p_\gamma(S)}
 \leq
 \frac{c\,\wt{\Phi_\gamma^{(\gamma^-)}}{\mathcal S_\gamma}
          \wt{\Phi_\beta^{(\gamma^-)}}{\mathcal S_\beta}}
      {p_{\gamma^-}(\mathcal S_\gamma)\,p_{\gamma^-}(\mathcal S_\beta)}
 \,e^{D_*(h+1)} .
\end{equation}
By \textbf{B2)} and \eqref{budget} at step $\gamma^-$, the two weighted norms divided by their respective weights are bounded by $f_k$ and $c f_{k'}$. Indeed, $\gamma\succ\gamma^-$, and the second bound holds even if the potential with label $\beta$ has already been block-diagonalized. Thus each normalized summand in \eqref{growth:normalized} is at most
\[
 \begin{aligned}
 c^2 f_k f_{k'}\,e^{D_*(h+1)}
 &= c^2\,\frac{ab^k}{(k+1)^2}\,\frac{ab^{k'}}{(k'+1)^2}\,e^{D_*(h+1)}\\
 &= c^2a^2 b^r e^{D_*}(be^{D_*})^h w_k w_{k'}
 \leq 2c^2a^2 b^r\,2^{-h} w_k w_{k'} ,
 \end{aligned}
\]
\endgroup
where $w_k:=(k+1)^{-2}$ for $k\ge0$. We used $k+k'=r+h$, $e^{D_*}\leq 2$ and $be^{D_*}\leq 1/2$.

We have $\sum_{k+k'=r+h}w_k w_{k'}\le16 w_{r+h}$, since on each half of the sum the larger index contributes at most $4 w_{r+h}$ and the sum of the other weights is less than two. For each $(k,k')$ there are at most two ordered pairs of intervals. Using $w_{r+h}\leq w_r$ and $\sum_{h\ge0}2^{-h}=2$, we obtain the following bound on the double sum in \eqref{growth:iteration}
\[
 \sum_{\substack{\gamma\in\mathcal L\\ \gamma\preceq\alpha}}\sum_\beta^{\prime}
 \frac{\wt{\delta_\gamma(\Phi_\beta^{(\gamma^-)})}{S}}{p_\gamma(S)}
 \leq 64c^2 a^2 b^r\sum_{h\ge0}
       2^{-h}w_{r+h}
 \leq 128c^2a^2 b^rw_r\leq f_r/2 .
\]
Adding the initial bound gives
\[
 \frac{\wt{\Phi_\zeta^{(\alpha)}}{S}}{p_\alpha(S)}
 \leq \frac{f_r}{2}+\frac{f_r}{2}=f_r,
\]
which proves the first inequality in \eqref{budget} for $\zeta\succ\alpha$. Case \textbf{A)} and the fact that previously block-diagonalized potentials remain unchanged give the second inequality. If $\alpha$ has a successor, we apply the argument of \eqref{relG} to that interval with the updated potentials. This gives both form bounds in point~\ref{ind:local}. The first case of \eqref{budget} bounds the potential on that interval by $1/64$ in its weighted norm, so Lemma~\ref{one} gives the local gap and the next unitary. This proves point~\ref{ind:local} at $\tau=\alpha$.

\emph{Terminal step.} All effective potentials at $(N^{\mathrm{cell}},1)$ commute with their respective vacuum projections. Define the total vacuum energy by
\begin{equation}\label{Efin}
 E_{\rm fin}:=\sum_{\beta\in\mathcal L}
 \langle\Om_{\mathcal S_\beta},\Phi_\beta^{(N^{\mathrm{cell}},1)}\Om_{\mathcal S_\beta}\rangle .
\end{equation}
The count in \eqref{relG}, now including the full interval, gives
\[
 K_{\Lambda,\varepsilon}^{(N^{\mathrm{cell}},1)}-E_{\rm fin}
 \ge(1-24ca)\sum_{J'} \mathfrak{H}_{J'}
 \ge(1-24ca)(1-|\Om\rangle\langle\Om|).
\]
The product vacuum attains $E_{\rm fin}$ and $1-24ca\ge3/4$. Thus the final Hamiltonian has a simple ground state and a gap of at least $1/2$. All unitaries, including $D$, preserve charge. Undoing the conjugations proves simplicity, neutrality and the asserted gap for \eqref{generalH}.
\end{proof}

\begin{remark*}
For the quartic interaction we could actually start with potentials on at most two cells and retain the same threshold of the coupling constant.
\end{remark*}

\begin{remark}[Rounded cells and boxes shorter than the reference length]\label{rounded}
Let $0<\varepsilon\le1$ and $d/\varepsilon\in\mathbb N$ as in Definition~\ref{def:coordinates}. We allow arbitrary $\ell\ge32$, including the case $d/\ell\in\mathbb N$ with $\ell/\varepsilon\notin\mathbb N$. For $d\ge\ell$ we set
\[
 N^{\mathrm{cell}}:=\lfloor d/\ell\rfloor,\qquad
 \ell':=d/N^{\mathrm{cell}}\in[\ell,2\ell),\qquad
 x_J:=1+(J-1)\ell'.
\]
Each cell now has physical length $\ell'$, so $K$ consecutive cells cover a physical length $K\ell'$ and still have $K-1$ internal edges. We use these endpoints in \eqref{cells} and keep $\ell=t^{-1/2}$ in the normalization of the potentials and in $m=\lfloor\ell/(8\varepsilon)\rfloor$. For $1\le J<N^{\mathrm{cell}}$, the last site of the left cell has index $r_J=\lceil J\ell'/\varepsilon\rceil$, since $X_{r_J}<x_{J+1}\le X_{r_J+1}$. The cut is the bond $(r_J,r_J+1)$ even when the interface lies strictly between its endpoints. Its midpoint differs from the interface by at most $\varepsilon/2$. Thus successive cuts are at least $\ell-\varepsilon$ apart, the collars are disjoint and the proof of Lemma~\ref{lem:support} applies. The cell sum in~\eqref{bareblocks} uses $i\in(\mathcal C_J)_\varepsilon$ directly and does not require the cell to be a union of unit intervals.

If $d<\ell$, we take $\Lambda$ as a single cell. There are no cuts, $D=1$, and the only potential has norm at most $\mathcal{V}\sqrt{t}$ by~\eqref{generalassumptions}. One application of Lemma~\ref{one} suffices. This completes the proof of Theorem~\ref{indthm} for all admissible meshes and lengths.
\end{remark}

\clearpage
\endgroup

\appendix
\section{Proof of the two-cell kinetic estimate (Lemma~\ref{fold})}\label{app:fold}

\setlength{\abovedisplayskip}{5pt plus 1pt minus 1.5pt}
\setlength{\belowdisplayskip}{5pt plus 1pt minus 1.5pt}
\setlength{\abovedisplayshortskip}{2pt plus 1pt}
\setlength{\belowdisplayshortskip}{3pt plus 1pt minus 1pt}
\begingroup
\setlength{\abovedisplayskip}{3.5pt plus 1pt minus 1.8pt}
\setlength{\belowdisplayskip}{3.5pt plus 1pt minus 1.8pt}
\setlength{\abovedisplayshortskip}{1pt plus 1pt}
\setlength{\belowdisplayshortskip}{2pt plus 1pt minus 1pt}
\setlength{\jot}{2pt}
Let $u:=\mathcal Rv$. By unitarity and the partition \eqref{partition}, the squared norm in \eqref{latt} satisfies
\[
 \sum_{i=1}^{n}|u_i|^2
 =\sum_{J=1}^{N^{\mathrm{cell}}}\sum_{i=l_J}^{r_J}|v_i|^2 .
\]
This gives the first term of the one-particle energy associated with each cell in \eqref{Aj}.

Fix the cut $(r_J,r_J+1)$. At the central pair the rotation angle is $\pi/4$, so
\[
 u_{r_J+1}-u_{r_J}=\sqrt2\,v_{r_J+1},\qquad
 \frac{|u_{r_J+1}-u_{r_J}|^2}{2\varepsilon^2}
 =\frac{|v_{l_{J+1}}|^2}{\varepsilon^2}.
\]
The energy associated with the crossing bond thus enters $h_{J+1}$ alone.

For $0\leq p<m$, consider two consecutive mirror pairs labeled by $p$ and $p+1$ (see Figure~\ref{fig:fold}). The two sites of these pairs belonging to $\mathcal C_J$ form the nearest-neighbor bond $(r_J-p-1,r_J-p)$, while the two sites belonging to $\mathcal C_{J+1}$ form the nearest-neighbor bond $(r_J+1+p,r_J+2+p)$. By~\eqref{rotation}, the combined contribution of these two bonds to the kinetic energy in the variable $u$ is
\[
 \frac{|u_{r_J-p-1}-u_{r_J-p}|^2+|u_{r_J+2+p}-u_{r_J+1+p}|^2}{2\varepsilon^2}
 =\frac{\|R_{p+1}\mathbf v_{p+1}-R_p\mathbf v_p\|^2}{2\varepsilon^2}.
\]
The same two bonds in $h_J\oplus h_{J+1}$ contribute
\[
 \frac{|v_{r_J-p-1}-v_{r_J-p}|^2+|v_{r_J+2+p}-v_{r_J+1+p}|^2}{2\varepsilon^2}
 =\frac{\|\mathbf v_{p+1}-\mathbf v_p\|^2}{2\varepsilon^2}.
\]
Subtracting the second expression from the first and summing over $0\leq p<m$ gives the right-hand side of~\eqref{bj}, i.e., the quadratic form $\langle v,z_J v\rangle$ associated with the operator $z_J$.

Pair $p$ lies at distance $(p+\tfrac12)\varepsilon$ from $x_J^{\rm cut}$. The interval of half-width $m\varepsilon$ ends midway between pairs $m-1$ and $m$. Since $R_m=1$, the bonds farther out are unchanged.

The rotation fixes the endpoint values, $u_1=v_1$ and $u_n=v_n$. Thus in \eqref{latt} we have
\[
 \frac{\sigma_-|u_1|^2}{2\varepsilon^2}=\frac{\sigma_-|v_1|^2}{2\varepsilon^2},
 \qquad
 \frac{\sigma_+|u_n|^2}{2\varepsilon^2}=\frac{\sigma_+|v_n|^2}{2\varepsilon^2}.
\]
At an endpoint of the chain with a combinatorial condition this term vanishes for every $v$. Summing over the disjoint rotation intervals gives
\[
 \mathcal R^*h_\varepsilon\mathcal R
 =\bigoplus_{J=1}^{N^{\mathrm{cell}}} h_J+\sum_{J=1}^{N^{\mathrm{cell}}-1}z_J .
\]

To estimate \eqref{bj}, put $\mathbf d_p:=\mathbf v_{p+1}-\mathbf v_p$ and
$\mathbf e_p:=(1-R_{p+1}^*R_p)\mathbf v_p$. Applying $R_{p+1}^*$ inside the first norm in~\eqref{bj} gives $\|\mathbf d_p+\mathbf e_p\|$, with $\|\mathbf e_p\|\le\frac{\pi}{4m}\|\mathbf v_p\|$ by~\eqref{slope}. For this cut we define the squared norm on the rotated sites and the kinetic energy of the bonds joining consecutive pairs by
\begin{equation}\label{collarenergies}
 M_J^{\rm cut}:=\sum_{p=0}^{m-1}\|\mathbf v_p\|^2,\qquad
 K_J^{\rm cut}:=\frac{1}{2\varepsilon^2}\sum_{p=0}^{m-1}\|\mathbf d_p\|^2 .
\end{equation}
Expanding the square and using Cauchy--Schwarz with the definitions in~\eqref{collarenergies}, we obtain
\begin{align}
 |\langle v,z_J v\rangle|
 &\le \frac{\pi}{4m\varepsilon^2}\sum_{p=0}^{m-1}\|\mathbf d_p\|\,\|\mathbf v_p\|
      +\frac{\pi^2}{32(m\varepsilon)^2}M_J^{\rm cut}\nonumber\\
 &\le \frac{\sqrt2\,\pi}{4m\varepsilon}\sqrt{K_J^{\rm cut}M_J^{\rm cut}}
      +\frac{\pi^2}{32(m\varepsilon)^2}M_J^{\rm cut}\nonumber\\
 &\le \left(\frac{\pi}{4\sqrt2\,m\varepsilon}
      +\frac{\pi^2}{32(m\varepsilon)^2}\right)(K_J^{\rm cut}+M_J^{\rm cut}).\label{app:kinetic-bound}
\end{align}
By~\eqref{Aj}, $K_J^{\rm cut}+M_J^{\rm cut}\le\langle v,(h_J\oplus h_{J+1})v\rangle$ for all four choices of boundary conditions. The coefficient in~\eqref{app:kinetic-bound} is precisely $\gamma_{m\varepsilon}$ in Lemma~\ref{fold}.

On each Fock sector we sum the one-particle form inequality over the particle and hole coordinates. With $\mathfrak H_J=\dG(h_J\oplus h_J)$ this gives
\[
 -\gamma_{m\varepsilon}(\mathfrak H_J+\mathfrak H_{J+1})
 \le \dG(z_J\oplus z_J)
 \le \gamma_{m\varepsilon}(\mathfrak H_J+\mathfrak H_{J+1}) .
\]

\clearpage
\endgroup
\begingroup
\section{Extension to higher-dimensional lattices}\label{app:higher}
\small
\setlength{\abovedisplayskip}{3.5pt plus 1pt minus 1.5pt}
\setlength{\belowdisplayskip}{3.5pt plus 1pt minus 1.5pt}
\setlength{\abovedisplayshortskip}{1pt plus 1pt}
\setlength{\belowdisplayshortskip}{2pt plus 1pt minus 1pt}
In spatial dimension $\nu\ge2$ we adapt the proof of~\cite[Theorem~3.3]{dfphigh} to the lattice of mesh $\varepsilon$ in $\Lambda:=[1,L]^\nu$. On each face of $\Lambda$ we independently choose Dirichlet or combinatorial boundary conditions. Without loss of generality, from now on we consider $t>0$.

\smallskip\noindent\textbf{Cells and interactions.} We set $\ell:=t^{-1/(\nu+1)}\ge32$ and $m:=\lfloor\ell/(8\varepsilon)\rfloor$. With $n$ as in~\eqref{coordinates}, we set $\Lambda_\varepsilon:=\{1,\ldots,n\}^\nu$ and $X_i:=(1+\varepsilon(i_\mu-1))_{\mu=1}^{\nu}$. We take $N^{\mathrm{cell}}$ aligned cells per axis (Remark~\ref{rem:aligned}). The other cases follow as in Remark~\ref{rounded}, one coordinate at a time. We replace $\sqrt{t}$ in \eqref{generalH} by $\ell^{-1}=t\ell^\nu$.

For each $Q\in\{1,\ldots,N^{\mathrm{cell}}\}^\nu$ set $\mathcal C_Q:=\prod_{\mu=1}^{\nu}\mathcal C_{Q_\mu}$ and $(\mathcal C_Q)_\varepsilon:=\prod_{\mu=1}^{\nu}(\mathcal C_{Q_\mu})_\varepsilon$. We assume that the bare potential $V^{\mathrm{bare}}_{Q,\varepsilon}$ satisfies the hypotheses of Theorem~\ref{indthm}, with the support condition generalized as follows. The operator $V^{\mathrm{bare}}_{Q,\varepsilon}$ is supported on the microscopic lattice sites whose macroscopic coordinates belong~to
\[
 \left(\prod_{\mu=1}^{\nu}[x_{Q_\mu}-2,x_{Q_\mu+1}+2]\right)\cap\Lambda .
\]
The support thus lies in the cell enlarged by two physical units in each direction. As in~\eqref{generalassumptions}, we fix a uniform bound $\mathcal{V}$ such that
\[
 \sup_{t,L,\varepsilon,Q}\|V^{\mathrm{bare}}_{Q,\varepsilon}\|\le\mathcal{V}<\infty .
\]

\medskip\noindent\textbf{Twisting the Laplacian.} Let $\Delta_\mu$ be the one-dimensional Laplacian in~\eqref{hlattice} with the boundary conditions chosen in direction $\mu$. We write $\iota_\mu(A)$ for the operator acting as $A$ in coordinate $\mu$ and as the identity in all other coordinates. We define
\[
 h_\varepsilon:=\one-\tfrac12\sum_{\mu=1}^{\nu}\iota_\mu(\Delta_\mu),
 \qquad H_{0,\Lambda,\varepsilon}:=\dG(h_\varepsilon\oplus h_\varepsilon).
\]
Only the Laplacians are summed over the coordinate directions. The identity operator in $h_\varepsilon$ contributes a single mass term to $H_{0,\Lambda,\varepsilon}$. This term is the total number operator $N$.

For each $\mu$ let $\mathcal R_\mu$ be the rotation of Definition~\ref{def:fold} in direction $\mu$. Then
\begin{equation}\label{app:directional-rotation}
 \mathcal R:=\bigotimes_{\mu=1}^{\nu}\mathcal R_\mu,\qquad
 \mathcal R^*\iota_\mu(\Delta_\mu)\mathcal R
 =\iota_\mu(\mathcal R_\mu^*\Delta_\mu\mathcal R_\mu).
\end{equation}
Indeed, $\mathcal R_\lambda^*\mathcal R_\lambda=\one$ for every $\lambda\ne\mu$. The crucial point is that the identity in~\eqref{app:directional-rotation} holds on the entire one-particle space, including the regions where rotations in different directions act simultaneously. Thus no additional kinetic terms arise at the intersections of the cuts.

Fixing the transverse coordinates, we apply Appendix~\ref{app:fold} on each line parallel to axis $\mu$. By~\eqref{central}, each crossing bond gives a positive one-site contribution to the cell on the side of increasing $\mu$-th coordinate.

\medskip\noindent\textbf{The reference kinetic operator of a cell.} Let $h_{Q_\mu}^{(\mu)}$ be the operator in~\eqref{Aj} for the interval $\mathcal C_{Q_\mu}$ in direction $\mu$, and let $\iota_{\mu,Q}$ denote the corresponding embedding in the one-particle space associated with the cell $\mathcal C_Q$. Each $h_{Q_\mu}^{(\mu)}$ already contains the identity. To count the mass only once, we set
\[
 h_Q:=\one_Q+\sum_{\mu=1}^{\nu}\iota_{\mu,Q}\bigl(h_{Q_\mu}^{(\mu)}-\one\bigr),
 \qquad \mathfrak H_Q:=\dG(h_Q\oplus h_Q)\ge N_Q .
\]
Here $\one_Q$ is the identity on the one-particle space associated with the cell $\mathcal C_Q$ and $N_Q:=N((\mathcal C_Q)_\varepsilon)$. The inequality follows from $h_{Q_\mu}^{(\mu)}\ge\one$ in every direction.

\medskip\noindent\textbf{The kinetic correction at a face.} Let $F$ be the internal face separating the cells $Q$ and $Q'$ with $Q'_\mu=Q_\mu+1$ and all other coordinates equal. The microscopic lines crossing $F$ are parallel to axis $\mu$ and indexed by the transverse coordinates $a:=(i_\lambda)_{\lambda\ne\mu}$ with $i_\lambda\in(\mathcal C_{Q_\lambda})_\varepsilon$. For $J:=Q_\mu$, let $z_J^{(a)}$ be the copy of $z_J$ in~\eqref{bj} on line $a$. The counterparts of $z_J$ and $\dG(z_J\oplus z_J)$ are
\[
 z_F:=\bigoplus_{a\text{ crossing }F}z_J^{(a)},\qquad
 \mathfrak Z_F:=\dG(z_F\oplus z_F).
\]
By~\eqref{app:directional-rotation}, summing the one-dimensional decompositions of Appendix~\ref{app:fold} over all directions gives
\[
 \mathcal R^*h_\varepsilon\mathcal R
 =\bigoplus_Q h_Q+\sum_F z_F ,
\]
where the sum counts each internal face $F$ of the partition of $\Lambda$ into cells once. We extend $z_F$ by zero outside the two adjacent cells sharing $F$.

For a fixed face $F$, let $h_J^{(a)}$ and $h_{J+1}^{(a)}$ be the one-dimensional reference operators~\eqref{Aj} on the segments of line $a$ in $\mathcal C_Q$ and $\mathcal C_{Q'}$, respectively. Taking the direct sum of the form inequalities of Lemma~\ref{fold} over the lines crossing $F$, we obtain
\[
 \pm z_F\le\gamma_{m\varepsilon}
 \bigoplus_{a\text{ crossing }F}\bigl(h_J^{(a)}\oplus h_{J+1}^{(a)}\bigr)
 \le\gamma_{m\varepsilon}(h_Q\oplus h_{Q'}).
\]
Indeed, each site of the two cells lies on exactly one of these lines. The direct sum thus counts the mass at each site once and includes all kinetic terms in direction $\mu$. The remaining terms in $h_Q\oplus h_{Q'}$ are the nonnegative kinetic terms in the transverse directions. At fixed rotation width $m\varepsilon$, the coefficient $\gamma_{m\varepsilon}$ is independent of the number of lines crossing $F$ and hence of the area of $F$.

Let $\Om_Q$ be the normalized Fock vacuum associated with the cell $\mathcal C_Q$. For a rectangle $R$ of cells let $\Om_R:=\bigotimes_{Q\in R}\Om_Q$. As in~\eqref{vac:local}, we define
\[
 P_{\{Q\}}:=|\Om_Q\rangle\langle\Om_Q|=\one_{\{0\}}(N_Q),\qquad
 P_R:=\prod_{Q\in R}P_{\{Q\}}=|\Om_R\rangle\langle\Om_R| .
\]
We extend each projection by the identity on the remaining cells. By second quantization of the one-particle bounds for both fermion species, we obtain
\[
 \mathfrak H_Q\Om_Q=0,\qquad \mathfrak H_Q\ge N_Q\ge\one-P_{\{Q\}},\qquad
 \pm\mathfrak Z_F\le\gamma_{m\varepsilon}(\mathfrak H_Q+\mathfrak H_{Q'}).
\]

\medskip\noindent\textbf{The rotated Hamiltonian.} Set $D:=\Gamma(\mathcal R\oplus\mathcal R)$. Since $m\varepsilon+2+2\varepsilon<\ell$, we assign $D^*V^{\mathrm{bare}}_{Q,\varepsilon}D$ to the rectangle $\{Q':|Q'_\mu-Q_\mu|\le1\ \text{for all }\mu\}$. This rectangle contains $Q$ and has at most three cells along each axis. Collecting the terms as in~\eqref{geninit}, we obtain
\[
 D^*H^\Lambda_{\varepsilon,\mathrm{bare}}(t)D=D^*\!\left(H_{0,\Lambda,\varepsilon}+\frac{1}{\ell}\sum_Q V^{\mathrm{bare}}_{Q,\varepsilon}\right)\!D=\sum_Q\mathfrak H_Q+\sum_R\Phi_R^{(o)} .
\]
Only the rectangle formed by the two cells sharing $F$ receives $\mathfrak Z_F$. Thus each rectangle receives at most one kinetic correction and at most $3^\nu$ rotated bare potentials. With $\mathfrak H_R:=\sum_{Q\in R}\mathfrak H_Q$ and $T_R:=\one+\mathfrak H_R$ as in~\eqref{norm}, we obtain
\[
 \wt{\Phi_R^{(o)}}{R}\le\gamma_{m\varepsilon}+3^\nu\mathcal{V}\ell^{-1}=\mathcal O_{\nu,\mathcal{V}}(\ell^{-1}).
\]
Setting $\widetilde V_R:=\ell\Phi_R^{(o)}$ gives
\[
 D^*H^\Lambda_{\varepsilon,\mathrm{bare}}(t)D
 =\sum_Q\mathfrak H_Q+\ell^{-1}\sum_R\widetilde V_R,
\]
where the potentials $\widetilde V_R$ satisfy the uniform relative form bound in~\cite[Eq.~(1.8)]{dfphigh}, with $\ell^{-1}$ playing the role of the coupling constant in~\cite{dfphigh}.

\medskip\noindent\textbf{Fermionic localization.} In one dimension the left-to-right ordering makes the cells of every interval consecutive. Already in a $2\times2$ square, the two rows and the two columns form four pairs of adjacent cells, whereas a linear ordering of the four cells has only three consecutive pairs.

For any set $R$ of cells, the \emph{even local CAR algebra} $\mathfrak A^+(R)$ is the linear span of the identity and all products of an even number of fields $a_i,a_i^*,b_i,b_i^*$ with every site index in $\bigcup_{Q\in R}(\mathcal C_Q)_\varepsilon$. For an even operator $Y$, support in $R$ means $Y\in\mathfrak A^+(R)$. This definition is independent of the ordering of the cells.

For each $R$ separately, we list the particle and hole modes in $R$ first, with a minus sign for each interchange of two occupied modes. In the resulting tensor product representation, the analogue of~\eqref{even-tensor-support} is
\[
 Y=Y_R\otimes\one_{R^c},\qquad
 R^c:=\{1,\ldots,N^{\mathrm{cell}}\}^{\nu}\setminus R ,
\]
where $Y_R$ acts on the Fock space associated with $R$. By the CAR, moving a field supported outside $R$ past $2p$ fields in $R$ gives the sign $(-1)^{2p}=1$. Thus even operators with disjoint supports commute.

\medskip\noindent\textbf{Induction over rectangles.} The block-diagonalization step $\tau$ acts on the rectangle $R_\tau$, where
\[
 \tau:=(K_1,\ldots,K_\nu,J_1,\ldots,J_\nu),\qquad
 R_\tau:=\prod_{\mu=1}^{\nu}\{J_\mu,\ldots,J_\mu+K_\mu-1\}.
\]
Here $1\le K_\mu\le N^{\mathrm{cell}}$ and $1\le J_\mu\le N^{\mathrm{cell}}+1-K_\mu$. We order the steps by increasing \emph{semiperimeter} $k:=\sum_\mu(K_\mu-1)$, the sum of the side lengths in cell edges. For equal $k$, we compare the tuples lexicographically, from left to right. At the first differing entry, the smaller value comes first.

As in Section~\ref{ind}, the Lie--Schwinger unitary $U_\tau$ block-diagonalizes the local Hamiltonian $\widehat G_{R_\tau}$ with respect to $P_{R_\tau}$ and $\one-P_{R_\tau}$. With $\tau^-$ the predecessor ($o$ at the first step), we have
\[
 \widehat G_{R_\tau}:=\mathfrak H_{R_\tau}+\sum_{R'\subseteq R_\tau}\Phi_{R'}^{(\tau^-)},
 \qquad [U_\tau\widehat G_{R_\tau}U_\tau^*,P_{R_\tau}]=0 .
\]
Rule $\mathcal A$ gives $[\Phi_{R_\tau}^{(\tau)},P_{R_\tau}]=0$. Since $(-1)^{\mathcal Q}=(-1)^N$, the charge-preserving local unitary $U_\tau$ is even. Thus $U_\tau\in\mathfrak A^+(R_\tau)$ and it commutes with potentials on rectangles disjoint from $R_\tau$. For a hooked potential on $R'$, the increment belongs to $\mathfrak A^+(R_\tau\cup R')$ and rule $\mathcal B$ assigns it to the smallest rectangle containing $R_\tau\cup R'$.

Fix $0<\rho\le1/2$. Since $\Phi_R^{(o)}=0$ for semiperimeter $r>2\nu$, we can choose $t$ sufficiently small that
\[
 \wt{\Phi_R^{(o)}}{R}\le \frac{\rho^{r+2}}{4(1+r)^{22\nu}}
\]
for every $R$. This extends the initialization in~\cite[Eq.~(2.30)]{dfphigh} to rectangles of size $r\le2\nu$.

\smallskip\noindent\textbf{The three regimes.} Fix a rectangle $R$ of semiperimeter $r$. In order to estimate the growth of the effective potential associated with $R$, we consider a block-diagonalization step labeled by $\tau$, associated with a rectangle $R_\tau\subsetneq R$ of semiperimeter $k<r$. The corresponding Lie--Schwinger unitary operator $U_\tau$ is supported on $R_\tau$. Following~\cite[Theorem~3.1]{dfphigh}, we distinguish three regimes according to the relative sizes of $k$ and $r$.
\begin{enumerate}[parsep=0pt,label=\textnormal{\arabic*)},leftmargin=2em,itemsep=2pt,topsep=3pt]
\item For $k\le b(r):=\lfloor r^{1/4}\rfloor$, we expand in branches and sum over weighted paths.
\item For $b(r)<k\le r-b(r)$, the hooked potential has size at least $r-k$, allowing a direct summation similar to that in the one-dimensional case.
\item Otherwise, following~\cite[Eq.~(3.73)]{dfphigh}, we insert the operator
\[
 \left(1+\sum_{Q\in R}(1-P_{\{Q\}})\right)^{-1/2}
\]
on both sides of each of the four blocks of $T_R^{-1/2}\Phi_R^{(\tau)}T_R^{-1/2}$ with respect to the projections $P_R$ and $\one-P_R$. The sum $\sum_{Q\in R}(\one-P_{\{Q\}})$ counts the cells of $R$ containing at least one particle or hole. This weight allows us to exploit the energy cost of occupying many cells.
\end{enumerate}

\smallskip\noindent\textbf{Uniform bound and local gap.} The potentials include the coupling constant $t$. For every $R$ of semiperimeter $r$ and every step $\tau$, induction gives the following bound with a constant $C_\nu$ depending only on $\nu$,
\begin{equation}\label{app:rectangle-bound}
 \wt{\Phi_R^{(\tau)}}{R}\le C_\nu\,\rho^{r+2}(1+r)^{-20\nu}.
\end{equation}
The number of rectangles $R$ of a given size $r$ that contain a fixed cell $Q$ can be estimated using the distances in cell edges from $Q$ to the two opposite faces of $R$ in each direction $\mu$,
\[
 d_\mu^-:=Q_\mu-\min_{Q'\in R}Q'_\mu,\quad d_\mu^+:=\max_{Q'\in R}Q'_\mu-Q_\mu,\quad
 \sum_{\mu=1}^{\nu}(d_\mu^-+d_\mu^+)=r .
\]
For fixed $Q$, the $2\nu$ nonnegative integers $d_1^-,d_1^+,\ldots,d_\nu^-,d_\nu^+$ determine $R$ uniquely. Indeed, a cell $Q'$ belongs to $R$ if and only if $Q_\mu-d_\mu^-\le Q'_\mu\le Q_\mu+d_\mu^+$ for every $\mu$. Each distance belongs to $\{0,\ldots,r\}$, so at most $(1+r)^{2\nu}$ rectangles of size $r$ contain $Q$. Hence \eqref{app:rectangle-bound} gives
\[
 \sum_{R\ni Q}\wt{\Phi_R^{(\tau)}}{R}
 \le C_\nu\rho^2\sum_{r\ge0}\frac{\rho^r}{(1+r)^{18\nu}}\le 2C_\nu\rho^2 .
\]
We choose $\rho$ so that $2C_\nu\rho^2\le1/64$. At step $\tau$ the local estimates of Section~\ref{single} apply since $P_{R_\tau}$ has rank one on the Fock space associated with $R_\tau$ and
\[
 \mathfrak H_{R_\tau}\Om_{R_\tau}=0,\qquad \mathfrak H_{R_\tau}\ge\one-P_{R_\tau} .
\]
After subtraction of the vacuum expectations, the $\nu$-dimensional version of Lemma~\ref{center} bounds the contribution of the block-diagonalized potentials per cell by $6C_\nu\rho^2\mathfrak H_Q$, with $6C_\nu\rho^2<1/4$. Thus the $\nu$-dimensional version of Lemma~\ref{one} applies at each step. The final step gives a simple neutral ground state and a gap of at least $1/2$, uniformly in $\varepsilon$ and $L$.

\endgroup
\pdfbookmark[1]{Acknowledgements}{acknowledgements}
\section*{Acknowledgements}
The authors acknowledge the use of ChatGPT (OpenAI) in the course of this research. Extensive mathematical discussions with this AI system contributed to the development of the twisting technique for the lattice Laplacian and its combination with the local Lie--Schwinger block-diagonalization method of~\cite{dfpr} and~\cite{dfphigh}. ChatGPT was also used in drafting and revising the manuscript and preparing the figures. The authors assume full responsibility for the mathematical content of this work.

\clearpage
\pdfbookmark[1]{References}{refs}


\begin{thebibliography}{99}
\fontsize{10pt}{11.65pt}\selectfont\hyphenation{arXiv}\setlength{\parskip}{0pt}\setlength{\parsep}{0pt}\setlength{\itemsep}{3.4pt plus 0.3pt minus 0.5pt}

\bibitem{dfpr}
S. Del Vecchio, J. Fr\"ohlich, A. Pizzo and S. Rossi,
\emph{Lie--Schwinger block-diagonalization and gapped quantum chains with unbounded interactions},
\href{https://doi.org/10.1007/s00220-020-03878-y}{Commun. Math. Phys. \textbf{381}, 1115--1152 (2021)}.
See also Theorem~4.5 of \href{https://arxiv.org/abs/1908.07450v2}{arXiv:1908.07450v2}.

\bibitem{yar}
D. A. Yarotsky,
\emph{Ground states in relatively bounded quantum perturbations of classical lattice systems},
\href{https://doi.org/10.1007/s00220-005-1456-9}{Commun. Math. Phys. \textbf{261}, 799--819 (2006)}.

\bibitem{bhm}
S. Bravyi, M. B. Hastings and S. Michalakis,
\emph{Topological quantum order: stability under local perturbations},
\href{https://doi.org/10.1063/1.3490195}{J. Math. Phys. \textbf{51}, 093512 (2010)}.

\bibitem{mz}
S. Michalakis and J. P. Zwolak,
\emph{Stability of frustration-free Hamiltonians},
\href{https://doi.org/10.1007/s00220-013-1762-6}{Commun. Math. Phys. \textbf{322}, 277--302 (2013)}.

\bibitem{mn}
A. Moon and B. Nachtergaele,
\emph{Stability of gapped ground state phases of spins and fermions in one dimension},
\href{https://doi.org/10.1063/1.5036751}{J. Math. Phys. \textbf{59}, 091415 (2018)}.

\bibitem{nsy}
B. Nachtergaele, R. Sims and A. Young,
\emph{Stability of the bulk gap for frustration-free topologically ordered quantum lattice systems},
\href{https://doi.org/10.1007/s11005-023-01767-8}{Lett. Math. Phys. \textbf{114}, 24 (2024)}.

\bibitem{hastings}
M. B. Hastings,
\emph{The stability of free Fermi Hamiltonians},
\href{https://arxiv.org/abs/1706.02270}{arXiv:1706.02270} (2017).

\bibitem{koma}
T. Koma,
\emph{Stability of the spectral gap for lattice fermions},
\href{https://arxiv.org/abs/2005.04548}{arXiv:2005.04548} (2020).

\bibitem{drs}
W. De Roeck and M. Salmhofer,
\emph{Persistence of exponential decay and spectral gaps for interacting fermions},
\href{https://doi.org/10.1007/s00220-018-3211-z}{Commun. Math. Phys. \textbf{365}, 773--796 (2019)}.

\bibitem{fp}
J. Fr\"ohlich and A. Pizzo,
\emph{Lie--Schwinger block-diagonalization and gapped quantum chains},
\href{https://doi.org/10.1007/s00220-019-03613-2}{Commun. Math. Phys. \textbf{375}, 2039--2069 (2020)}.

\bibitem{dfprhigh}
S. Del Vecchio, J. Fr\"ohlich, A. Pizzo and S. Rossi,
\emph{Local iterative block-diagonalization of gapped Hamiltonians: a new tool in singular perturbation theory},
\href{https://doi.org/10.1063/5.0084552}{J. Math. Phys. \textbf{63}, 073503 (2022)}.

\bibitem{aklt}
S. Del Vecchio, J. Fr\"ohlich, A. Pizzo and A. Ranallo,
\emph{Boundary effects and the stability of the low energy spectrum of the AKLT model},
\href{https://doi.org/10.1016/j.jfa.2025.111269}{J. Funct. Anal. \textbf{290}, no.~5, 111269 (2026)}.

\bibitem{xxz}
S. Del Vecchio, J. Fr\"ohlich, A. Pizzo and A. Ranallo,
\emph{Low energy spectrum of the XXZ model coupled to a magnetic field},
\href{https://doi.org/10.1016/j.aim.2026.111012}{Adv. Math. \textbf{498}, 111012 (2026)}.

\bibitem{gjs}
J. Glimm, A. Jaffe and T. Spencer,
\emph{The particle structure of the weakly coupled $P(\phi)_2$ model and other applications of high temperature expansions},
Part~I: \emph{Physics of Quantum Field Models}, pp.~132--198, Part~II: \emph{The Cluster Expansion}, pp.~199--242,
in \emph{Constructive Quantum Field Theory}, G. Velo and A. S. Wightman (eds.),
Lecture Notes in Physics \textbf{25}, Springer (1973).

\bibitem{dfphigh}
S. Del Vecchio, J. Fr\"ohlich and A. Pizzo,
\emph{Block-diagonalization of infinite-volume lattice Hamiltonians with unbounded interactions},
\href{https://doi.org/10.1016/j.jfa.2022.109734}{J. Funct. Anal. \textbf{284}, 109734 (2023)}.

\bibitem{lnswy}
M. Lemm, B. Nachtergaele, S. Schraven, S. Warzel and A. Young,
\emph{The neutral gap and topological triviality of the Laughlin state on a thin torus},
\href{https://arxiv.org/abs/2612.19449}{arXiv:2612.19449} (2026).

\bibitem{grover}
T. Grover,
\emph{Rigorous lower bound on the Mott gap in the Hubbard model on arbitrary graphs},
\href{https://arxiv.org/abs/2612.19847}{arXiv:2612.19847} (2026).

\bibitem{teufel}
S. Teufel,
\emph{Local determination of low-energy states and gap stability in quantum spin chains},
\href{https://arxiv.org/abs/2612.37712}{arXiv:2612.37712} (2026).

\bibitem{kt}
T. Kennedy and H. Tasaki,
\emph{Hidden symmetry breaking and the Haldane phase in $S=1$ quantum spin chains},
\href{https://doi.org/10.1007/BF02097239}{Commun. Math. Phys. \textbf{147}, 431--484 (1992)}.

\bibitem{allny}
H. Abdul-Rahman, M. Lemm, A. Lucia, B. Nachtergaele and A. Young,
\emph{A class of two-dimensional AKLT models with a gap},
in \emph{Analytic Trends in Mathematical Physics},
\href{https://doi.org/10.1090/conm/741/14917}{Contemp. Math. \textbf{741}, 1--21 (2020)}.

\bibitem{lmy}
A. Lucia, A. Moon and A. Young,
\emph{Stability of the spectral gap and ground state indistinguishability for a decorated AKLT model},
\href{https://doi.org/10.1007/s00023-023-01398-8}{Ann. Henri Poincar\'e \textbf{25}, 3603--3648 (2024)}.

\bibitem{bh}
S. Bravyi and M. B. Hastings,
\emph{A short proof of stability of topological order under local perturbations},
\href{https://doi.org/10.1007/s00220-011-1346-2}{Commun. Math. Phys. \textbf{307}, 609--627 (2011)}.

\bibitem{hlsm}
M. B. Hastings,
\emph{Lieb--Schultz--Mattis in higher dimensions},
\href{https://doi.org/10.1103/PhysRevB.69.104431}{Phys. Rev. B \textbf{69}, 104431 (2004)}.

\bibitem{hw}
M. B. Hastings and X.-G. Wen,
\emph{Quasiadiabatic continuation of quantum states: The stability of topological ground-state degeneracy and emergent gauge invariance},
\href{https://doi.org/10.1103/PhysRevB.72.045141}{Phys. Rev. B \textbf{72}, 045141 (2005)}.

\bibitem{bmns}
S. Bachmann, S. Michalakis, B. Nachtergaele and R. Sims,
\emph{Automorphic equivalence within gapped phases of quantum lattice systems},
\href{https://doi.org/10.1007/s00220-011-1380-0}{Commun. Math. Phys. \textbf{309}, 835--871 (2012)}.

\end{thebibliography}
\end{document}